\newif\ifapj \apjtrue
\newif\ifusemnras \usemnrasfalse
\ifapj
\documentclass[twocolumn]{aastex701}
\newcommand{\mybibstyle}{aasjournalv7}\newcommand{\onecol}{\columnwidth}
\else\ifusemnras
\documentclass[fleqn,usenatbib]{mnras}\newcommand{\mybibstyle}{mnras}\newcommand{\onecol}{\columnwidth}
\else
\documentclass[11pt,a4paper]{article}\usepackage[margin=2.2cm]{geometry}\usepackage[authoryear,round]{natbib}
\newcommand{\mybibstyle}{apalike}\newcommand{\onecol}{0.55\textwidth}
\fi\fi
\usepackage{graphicx}
\usepackage{amsmath,amssymb}
\ifapj\else\usepackage[T1]{fontenc}\fi
\renewcommand{\topfraction}{0.85}\renewcommand{\bottomfraction}{0.6}\renewcommand{\textfraction}{0.1}
\renewcommand{\floatpagefraction}{0.9}
\renewcommand{\dbltopfraction}{0.8}\renewcommand{\dblfloatpagefraction}{0.99}
\usepackage{xcolor}
\ifapj\else
\usepackage{hyperref}
\hypersetup{colorlinks=true,linkcolor=red!45!black,citecolor=red!45!black,urlcolor=red!45!black}
\fi
\providecommand{\textsc}[1]{{\scshape #1}}
\newcommand{\gaia}{\textit{Gaia}}
\newcommand{\msun}{\,M$_\odot$}

\definecolor{debatrigreen}{RGB}{34,139,34}

\makeatletter\@ifundefined{NAT@nmfmt}{}{\newcommand{\gbh@first}[1]{\ignorespaces #1}%
\renewcommand{\NAT@nmfmt}[1]{{\NAT@up\expandafter\gbh@first #1}}}\makeatother

\newcommand{\Nbh}{26}
\newcommand{\Ncombined}{4}
\newcommand{\Ndetinj}{9\,851}

\newcommand{\Ngiantobs}{3}

\newcommand{\Nheavyword}{Two BHs}
\newcommand{\Ninjected}{250\,000}
\newcommand{\Nmet}{23}
\newcommand{\Nmetpoor}{3}
\newcommand{\Nmp}{3}
\newcommand{\Nmpexp}{0.4}
\newcommand{\Norbital}{21}

\newcommand{\Nth}{16}
\newcommand{\Nthdis}{12}
\newcommand{\Nthexcl}{3}
\newcommand{\Nthviable}{1}

\newcommand{\Pmed}{1140^{+820}_{-950}}
\newcommand{\Pmedalow}{647^{+1100}_{-510}}
\newcommand{\Pmedfisher}{1940^{+670}_{-620}}

\newcommand{\Pmedparhi}{1060}
\newcommand{\Pmedparlo}{504}

\newcommand{\betaimf}{0.40}
\newcommand{\betaimfhi}{0.60}
\newcommand{\betaimflo}{0.27}

\newcommand{\bpmeas}{the low-mass edge and the location of the second peak}
\newcommand{\bpmmin}{6.6^{+1.2}_{-2.9}}
\newcommand{\bpmuone}{8.7^{+8.0}_{-2.1}}

\newcommand{\bpprlim}{the location of the first peak, the break mass, the slope below the break and the slope above the break}
\newcommand{\bptvhi}{0.0001}
\newcommand{\distobs}{1.2}
\newcommand{\distpred}{2.3}
\newcommand{\distpredhi}{2.9}
\newcommand{\distpredlo}{1.8}

\newcommand{\dmuten}{-1.7^{+1.5}_{-1.8}}

\newcommand{\edgeround}{6}
\newcommand{\emed}{0.484^{+0.090}_{-0.085}}
\newcommand{\fabovetwenty}{0.063^{+0.079}_{-0.043}}
\newcommand{\fabovetwentynosel}{0.080^{+0.094}_{-0.055}}
\newcommand{\fcirc}{0.107^{+0.073}_{-0.034}}
\newcommand{\fecc}{0.175^{+0.060}_{-0.072}}
\newcommand{\fehmed}{-0.1}
\newcommand{\fgapUL}{0.14}
\newcommand{\fgapULalow}{0.12}
\newcommand{\fgapULalt}{0.11}
\newcommand{\fgapULcoarse}{0.12}
\newcommand{\fgapULpct}{14}
\newcommand{\fgapULselhi}{0.14}
\newcommand{\fgapULsello}{0.10}

\newcommand{\freebest}{the power law}

\newcommand{\fthirtyfortyUL}{0.062}

\newcommand{\giantpredhipct}{65}
\newcommand{\giantpredlopct}{35}
\newcommand{\giantpredpct}{50}
\newcommand{\gscale}{-0.27^{+0.14}_{-0.08}}
\newcommand{\gwK}{8\,200}

\newcommand{\gwcomppredlow}{6}
\newcommand{\gwcomppredlowhi}{10}
\newcommand{\gwcomppredlowlo}{2}

\newcommand{\gwcompref}{GWTC-4.0}
\newcommand{\gwerrpredlow}{3}
\newcommand{\gwerrpredlowhi}{7}
\newcommand{\gwerrpredlowlo}{1}

\newcommand{\gwkeff}{784}
\newcommand{\gwlowedge}{8}

\newcommand{\gwpredlow}{2}
\newcommand{\gwpredlowhi}{5}
\newcommand{\gwpredlowlo}{0}
\newcommand{\gwpredtwenty}{4}
\newcommand{\gwpredtwentyhi}{8}
\newcommand{\gwpredtwentylo}{2}
\newcommand{\gwsecpredlow}{8}
\newcommand{\gwsecpredlowhi}{13}
\newcommand{\gwsecpredlowlo}{4}

\newcommand{\heavylist}{BH3 and BH15}

\newcommand{\lnBFbptwop}{-1.2}
\newcommand{\lnBFbptwopalt}{+1.8}
\newcommand{\lnBFbptwoperr}{0.2}
\newcommand{\lnBFcap}{+1.7}
\newcommand{\lnBFdelayedcut}{-4.3}
\newcommand{\lnBFdelayedstated}{-7.3}
\newcommand{\lnBFfryercut}{-6.0}
\newcommand{\lnBFfryerstated}{-12.6}
\newcommand{\lnBFgwcomp}{+4.3}
\newcommand{\lnBFgwnoBHfifteen}{-0.7}
\newcommand{\lnBFgwnoBHthree}{0.0}
\newcommand{\lnBFgwnoWD}{+1.9}
\newcommand{\lnBFgwnoheavy}{-4.6}
\newcommand{\lnBFgworbits}{+2.0}
\newcommand{\lnBFgwsec}{+4.2}
\newcommand{\lnBFgwshape}{+2.3}
\newcommand{\lnBFgwshapealt}{+0.6}

\newcommand{\lnBFgwshapeerr}{0.1}

\newcommand{\lnBFgwshapepl}{+2.3}

\newcommand{\lnBFplplvk}{0.0}
\newcommand{\lnBFplplvkalt}{+2.5}
\newcommand{\lnBFrapidcut}{-1.5}
\newcommand{\lnBFrapidstated}{-1.3}
\newcommand{\lnBFshift}{+2.0}
\newcommand{\lnBFshiftalt}{+1.5}

\newcommand{\lnBFshiftnoBHfifteen}{+0.3}
\newcommand{\lnBFshiftnoBHthree}{-0.9}

\newcommand{\lnBFshiftnoheavy}{-2.5}

\newcommand{\lnBFten}{+0.6}
\newcommand{\lnBFthbest}{-1.3}
\newcommand{\lnBFthbesthi}{-0.1}
\newcommand{\lnBFthbestlo}{-1.3}
\newcommand{\lnBFthirtyfive}{+0.3}

\newcommand{\lvkmmin}{4.5^{+2.0}_{-1.3}}
\newcommand{\lvkmuone}{9.91^{+0.38}_{-0.66}}
\newcommand{\lvkmutwo}{32.3^{+4.4}_{-5.8}}
\newcommand{\mcutfabove}{0.067^{+0.077}_{-0.048}}
\newcommand{\mcuthi}{4.5}
\newcommand{\mcutlo}{3.0}
\newcommand{\mcutmmed}{8.68^{+0.97}_{-0.50}}
\newcommand{\mcutmmin}{6.2^{+1.1}_{-1.1}}
\newcommand{\mcutone}{3.4}
\newcommand{\metal}{{[}M/H{]}}
\newcommand{\metalpoprange}{1}
\newcommand{\metpoorlist}{BH3, BH5, BH15}
\newcommand{\mfive}{6.2^{+1.3}_{-2.7}}

\newcommand{\mmed}{9.01^{+0.58}_{-0.77}}
\newcommand{\mmedfisher}{8.97^{+0.59}_{-0.78}}
\newcommand{\mmednosel}{9.18^{+0.58}_{-0.71}}
\newcommand{\mninetyfive}{24^{+21}_{-11}}

\newcommand{\mninetynineshiftminusone}{36^{+14}_{-9}}

\newcommand{\mninetynineshiftzero}{18.9^{+8.9}_{-3.8}}
\newcommand{\mobsmax}{37.4}
\newcommand{\mobsmin}{6.0}
\newcommand{\modegwcomp}{9.72^{+0.43}_{-0.75}}
\newcommand{\modegwprim}{9.92^{+0.37}_{-0.45}}
\newcommand{\modegwsec}{8.3^{+0.6}_{-1.5}}
\newcommand{\modepl}{7.90^{+0.77}_{-0.83}}
\newcommand{\mplist}{BH3, BH5 and BH15}
\newcommand{\mpshare}{1.7}
\newcommand{\mpsharelocal}{0.5}
\newcommand{\mupriorten}{6--16}
\newcommand{\mupriorthirtyfive}{20--50}
\newcommand{\muten}{8.2^{+1.3}_{-1.7}}
\newcommand{\muthirtyfive}{33.5^{+6.6}_{-7.5}}
\newcommand{\nobsten}{12}
\newcommand{\nobsthirtyfive}{2}
\newcommand{\nomet}{BH6, BH10, BH21}
\newcommand{\obslow}{8}
\newcommand{\obstwenty}{2}
\newcommand{\pbumpten}{0.76}
\newcommand{\pbumpthirtyfive}{0.01}
\newcommand{\peakfrachi}{94}
\newcommand{\peakfraclo}{15}
\newcommand{\pexcessnoBHfifteen}{0.08}
\newcommand{\pexcessnoBHthree}{0.11}

\newcommand{\pgwcomplow}{0.21}
\newcommand{\pgwerrlow}{0.03}
\newcommand{\pgwseclow}{0.61}
\newcommand{\pgwtwenty}{0.14}
\newcommand{\pgwtwentyword}{so few}

\newcommand{\plalpha}{4.3^{+1.5}_{-1.1}}
\newcommand{\plbeta}{0.42^{+0.25}_{-0.21}}

\newcommand{\plmmed}{9.10^{+0.79}_{-0.72}}
\newcommand{\plmmin}{6.1^{+1.3}_{-1.8}}
\newcommand{\plmninetyfive}{18.4^{+9.4}_{-3.8}}

\newcommand{\plpmu}{31^{+11}_{-24}}

\newcommand{\pmodeplprim}{>0.99}
\newcommand{\pmodeplsec}{0.66}
\newcommand{\ppcP}{0.41}

\newcommand{\ppce}{0.35}
\newcommand{\ppcmax}{0.49}
\newcommand{\ppcmin}{0.46}
\newcommand{\ppeaktenlower}{0.96}

\newcommand{\predhiten}{19}
\newcommand{\predhithirtyfive}{1}
\newcommand{\predloten}{9}
\newcommand{\predlothirtyfive}{0}
\newcommand{\predten}{14}
\newcommand{\predthirtyfive}{0}

\newcommand{\sigpeakten}{1.7}

\newcommand{\thbest}{Vink et al. (2001) winds with the rapid engine}
\newcommand{\thfgapdelayed}{17--58}
\newcommand{\thfgapfryer}{10--39}

\newcommand{\thgapfachi}{4.1}
\newcommand{\thgapfaclo}{1.2}

\newcommand{\thsens}{3.3}
\newcommand{\thsensbest}{1.1}
\newcommand{\thwhi}{2.09}
\newcommand{\thwlo}{0.64}

\newcommand{\wten}{8--12}
\newcommand{\wthirtyfive}{30--40}

\providecommand{\pexcessnoBHthree}{0.11}        
\providecommand{\pexcessnoBHfifteen}{0.08}      
\providecommand{\peakfraclo}{15}                
\providecommand{\peakfrachi}{94}
\providecommand{\lnBFgwnoBHthree}{0.0}          
\providecommand{\lnBFgwnoBHfifteen}{-0.7}
\providecommand{\lnBFgwnoheavy}{-4.6}           
\providecommand{\lnBFgwnoWD}{+1.9}              
\providecommand{\lnBFgworbits}{+2.0}            
\providecommand{\lnBFshiftnoBHthree}{-0.9}      
\providecommand{\lnBFshiftnoBHfifteen}{+0.3}
\providecommand{\lnBFshiftnoheavy}{-2.5}
\providecommand{\fgapULsello}{0.10}             
\providecommand{\fgapULselhi}{0.14}
\providecommand{\fgapULalow}{0.12}              
\providecommand{\Pmedalow}{647^{+1100}_{-510}}  
\providecommand{\thgapfaclo}{1.2}               
\providecommand{\thgapfachi}{4.1}
\providecommand{\distobs}{1.2}                  
\providecommand{\distpred}{2.3}                 
\providecommand{\distpredlo}{1.8}
\providecommand{\distpredhi}{2.9}
\providecommand{\Ngiantobs}{3}                  
\providecommand{\giantpredpct}{50}              
\providecommand{\giantpredlopct}{35}
\providecommand{\giantpredhipct}{65}
\providecommand{\gwpredlow}{2}                  
\providecommand{\gwpredlowlo}{0}                
\providecommand{\gwpredlowhi}{5}
\providecommand{\obslow}{8}                     
\providecommand{\gwlowedge}{8}                  
\providecommand{\betaimf}{0.40}                 
\providecommand{\betaimflo}{0.27}
\providecommand{\betaimfhi}{0.60}
\providecommand{\plpmu}{31^{+11}_{-24}}         
\providecommand{\lvkmutwo}{32.3^{+4.4}_{-5.8}}  
\providecommand{\gwcompref}{GWTC-4.0}           
\newcommand{\gwfivename}{GWTC-5.0}
\ifx\gwcompref\gwfivename

\else

\fi
\ifdefined\metalpoprange

\else

\fi
\newif\ifgwerrdone
\ifdefined\pgwerrlow \gwerrdonetrue \fi
\newif\ifgwsecdone
\ifdefined\pgwerrlow\ifdefined\pgwseclow\ifdefined\pgwcomplow\ifdefined\gwsecpredlow\ifdefined\gwcomppredlow
\ifdefined\lnBFgwsec\ifdefined\lnBFgwcomp\ifdefined\modegwsec\ifdefined\modegwcomp\ifdefined\modegwprim
\gwsecdonetrue \fi\fi\fi\fi\fi\fi\fi\fi\fi\fi
\newcommand{\gwmuprim}{9.8^{+0.3}_{-0.6}}       
\newcommand{\gwmucomp}{9.0^{+0.4}_{-1.2}}       
\newcommand{\gwqpeak}{0.71^{+0.12}_{-0.11}}     
\newcommand{\abstracttext}{The fourth \gaia{} data release contains \Nbh{} dormant black holes (BHs) with luminous companions. We infer their intrinsic mass distribution with a hierarchical Bayesian analysis that forward-models the selection of the published catalogue. The underlying distribution is concentrated at 7--10\msun, with a median of $\mmed{}$\msun{} and a power-law decline of slope $\plalpha{}$ above $\simeq$\edgeround{}\msun; only a fraction $\fabovetwenty{}$ of the BHs exceed 20\msun. The data do not distinguish a steep power law from a peak near 8\msun. Adopted as the \gaia{} mass spectrum, the primary-mass distribution of merging BHs detected in gravitational waves (GWs), which peaks near 10\msun, is not disfavoured by the Bayesian evidence but predicts too few BHs below \gwlowedge\msun; the secondary masses, the lighter BH of each pair, show no such shortfall. A metallicity-dependent mass spectrum is modestly preferred, owing to the two most massive BHs: BH3 and BH15 (\wthirtyfive\msun) both have companions with [M/H]~$< -1$. If metallicity sets their masses, neither BH need be the product of earlier mergers, and a high mass does not by itself indicate a dynamical origin. Single-star models reproduce the bulk of the masses only with strong winds at near-solar metallicity, but such winds cannot produce the heaviest BHs with solar or super-solar companions. Above the $\sim$5\msun{} targeted by the catalogue, dormant BHs provide a mass spectrum of BHs from near-solar-metallicity stars, to set beside that of merging BHs.}
\begin{document}
\title{The Mass Spectrum of \gaia{} Black Holes: Stellar Winds, Metallicity, and Gravitational Waves}
\ifapj
\shorttitle{The mass spectrum of \gaia{} black holes}
\shortauthors{Chattopadhyay et al.}
\fi
\ifapj
\author[gname=Debatri,sname=Chattopadhyay]{Debatri Chattopadhyay}
\affiliation{Department of Physics \& Astronomy, Texas Tech University, Lubbock, TX 79409, USA}
\email[show]{debatri.chattopadhyay@ttu.edu}
\author[gname=Daniel,sname='Marin Pina']{Daniel Mar\'in Pina}
\affiliation{Universit\"at Heidelberg, Zentrum f\"ur Astronomie (ZAH), Institut f\"ur Theoretische Astrophysik, Albert-Ueberle-Str. 2, 69120,\\ $^{\,}$ Heidelberg, Germany}
\email{daniel.marin@uni-heidelberg.de}
\author[gname='Thomas J.',sname=Maccarone]{Thomas J. Maccarone}
\affiliation{Department of Physics \& Astronomy, Texas Tech University, Lubbock, TX 79409, USA}
\email{thomas.maccarone@ttu.edu}
\fi

\ifapj
\begin{abstract}
\abstracttext
\end{abstract}
\fi

\section{Introduction}
\label{sec:intro}

The masses of stellar black holes (BHs) carry the history of how massive stars evolve and die: how much mass their
winds remove before core collapse \citep{vink2001, bjorklund2023, romagnolo2026a, romagnolo2026b}, whether the
supernova engine acts rapidly enough to unbind the envelope \citep{fryer2012, belczynski2012, fryer2022}, a process that three-dimensional simulations now follow from collapse to explosion or BH formation \citep[e.g.][]{burrows2023bh, burrows2024}, and where
pair instability halts BH formation \citep{spera2017, marchant2019, farmer2019, antonini2026}.  
Because line-driven winds weaken
towards low metallicity, metal-poor stars are expected to leave heavier BHs
\citep{mapelli2009, belczynski2010, spera2015}.

Dynamical masses of BHs in X-ray
binaries cluster at 5--10\msun{} \citep{bailyn1998, ozel2010, farr2011} and reveal a lack of remnants between the heaviest neutron stars and the lightest BHs, the lower mass gap. Selection and measurement systematics may contribute to this dearth \citep{kreidberg2012}--- a dynamical mass can usually be measured only in quiescence, so persistently accreting systems are missed, including the candidate low-mass BH 4U\,1957+11 \citep{gomez2015}. A recent compilation of 40 BHs with
electromagnetic mass measurements, which adds dormant BHs in binaries and the isolated BH found by astrometric
microlensing \citep{sahu2022, lamlu2023} to those in X-ray binaries, finds a dominant component at
$8.2\pm0.5$\msun{} and a smooth decline (not a sharp
`gap') below 5\msun{} \citep{nambena2026}. Gravitational waves (GWs) have meanwhile detected and inferred the masses of merging BHs:
the primary-mass distribution in GWTC-4.0 and GWTC-5.0 is well modelled as a power law-like continuum, with a peak near 10\msun{} and a
further feature near 35\msun{} \citep{lvk2025gwtc4pop, lvk2026gwtc5pop}, and the GW sample contains objects inside
the putative lower mass gap \citep{lvk2024gw230529, biscoveanu2023}.



The birth mass function of stellar-mass black holes can provide a crucial test of supernova explosion mechanisms (e.g.\ \citealt{belczynski2012}). Wide binaries are, at present, the cleanest probe of this mass function, as they are far less likely to have had an episode of accretion or common envelope evolution than X-ray binaries (which are necessarily accreting, and typically go through common envelopes -- e.g.\ \citealt{Paczynski1976, ivanova2013}) and gravitational wave sources (for which the preferred channels usually also involve phases of both common envelope evolution and accretion; e.g.\ \citealt{mapelli2020review, mandelfarmer2022}). Some wide binaries may be disrupted during black hole formation, which must be modelled, and some may originate in star clusters, often identifiable from the companion. However, their black holes are unlikely to have grown, so present-day masses reflect birth masses. Only black holes discovered via microlensing \citep{sahu2022, lamlu2023} have the potential to provide similarly pristine samples, but even there, some objects may have formed in massive binaries which were disrupted by their second supernovae after some mass transfer has taken place.

\gaia{} has begun to provide a sample of such wide binaries. \gaia{} DR3 astrometry revealed \gaia{} BH1 and
BH2, $\sim$9\msun{} BHs with a Sun-like and a red-giant companion, respectively, in au-scale orbits
\citep{elbadry2023bh1, elbadry2023bh2, chakrabarti2023}, and pre-release DR4 astrometry revealed \gaia{} BH3, a
$\sim$33\msun{} BH (31.1\msun{} in the DR4 solution) orbited by a metal-poor giant \citep{panuzzo2024}. These
binaries are detached, in the sense that no significant mass is transferred to the BH, and they are far too
wide to merge within a Hubble time; the BH masses are calculated from the orbits.

The
fourth data release now provides a catalogue of \Nbh{} such systems \citep{gaiadr4bh}, enough to treat the dormant BHs
as a population \citep[see][for a review of the earlier discoveries]{elbadry2024review}, although their origin and formation environment remain debated. 
The orbits of \gaia{} BH1 and BH2 are tighter than the radii that their BH progenitors would have reached as
supergiants, yet wider than expected after a common envelope \citep{elbadry2023bh1, elbadry2023bh2}. Isolated
binaries can produce them if mass transfer is strongly non-conservative \citep{olejak2026, mapelli2026}, and assembly by
dynamical encounters in star clusters has been proposed for both \gaia{} BH1 and BH2 in the Galactic disc \citep{rastello2023, dicarlo2024, tanikawa2024} and for \gaia{} BH3 in the halo \citep{marinpina2024, marinpina2026}.
Following early estimates \citep{barstow2014}, population models of isolated binaries predicted up to hundreds of
detections over the full mission \citep{chawla2022}. Passed through a model of the \gaia{} orbit pipeline that accounts for the selection effects \citep[\textsc{gaiamock};][]{gaiamock}, the same population yields only $3^{+6}_{-3}$ detectable systems in DR4. Models in which the BHs acquire their companions dynamically in star clusters, scaled to the DR3 discoveries, yield about 30 \citep{nagarajan2025}, and models of this dynamical channel were also used to predict the DR4 yield before the release \citep{marinpina2026b}. A first
comparison of the DR4 orbits with such models favours a mixture of the two channels \citep{marinpina2026dr4}.

\gaia{} finds dormant BHs through the
astrometric wobble of their companions, which grows with the BH mass and with the size of the orbit, or through the variation of their radial
velocities, which favours close orbits; the orbit must also be covered by the observations. For astrometric orbits, which all but one of the systems have,
sensitivity is therefore highest at periods of a few hundred to a few thousand
days, comparable to the 5.5\,yr of data in DR4, and disappears at much longer periods. The catalogue adds a further selection criterion; it was built to contain unseen companions more massive than $\sim$5\msun{} and more than twice as
massive as the luminous star \citep{gaiadr4bh}. Objects of
2.5--5\msun{} already appeared rarer among the compact companions in DR3 astrometric binaries than among GW sources
\citep{fishbach2025}, but in the DR4 BH catalogue their absence is by construction
(Section~\ref{sec:data}). Population studies of GW sources face a similar problem and solve it with a
hierarchical likelihood that includes the selection function \citep{loredo2004, mandel2019, thrane2019}. The same
approach has been applied to the astrometric compact-object binaries of \gaia{} DR3, where it gives the numbers of
white dwarf, neutron star and BH companions in the solar neighbourhood \citep{yamaguchi2026}, and to the
neutron star candidates among them \citep{shariat2026}; the BHs then known were too few to constrain a mass spectrum.

In this study we apply the same method to the \gaia{} DR4 BHs. We compute the selection function by forward-modelling \gaia{}'s scanning law and astrometric solution cascade with \textsc{gaiamock} \citep{gaiamock}, together with the criteria of the catalogue (Section~\ref{sec:data}), and infer the BH mass distribution, fitting the distributions of orbital period and eccentricity jointly (Sections~\ref{sec:method} and \ref{sec:results}). We then compare the inferred mass spectrum with that of merging BHs, both by fitting the \gaia{} BHs with the models and priors of the LIGO--Virgo--KAGRA (LVK) Collaboration and by testing the GW mass distribution itself as a description of the \gaia{} masses (Section~\ref{sec:lvk}). Section~\ref{sec:theory} compares it with the mass functions of single stars for a range of wind and supernova prescriptions, and Section~\ref{sec:metal} relates the BH masses to the metallicities of the companions. Section~\ref{sec:disc} discusses the results and Section~\ref{sec:conc} summarises our conclusions.

\section{The sample and its selection}
\label{sec:data}
\begin{figure*}
\centering
\includegraphics[width=\textwidth]{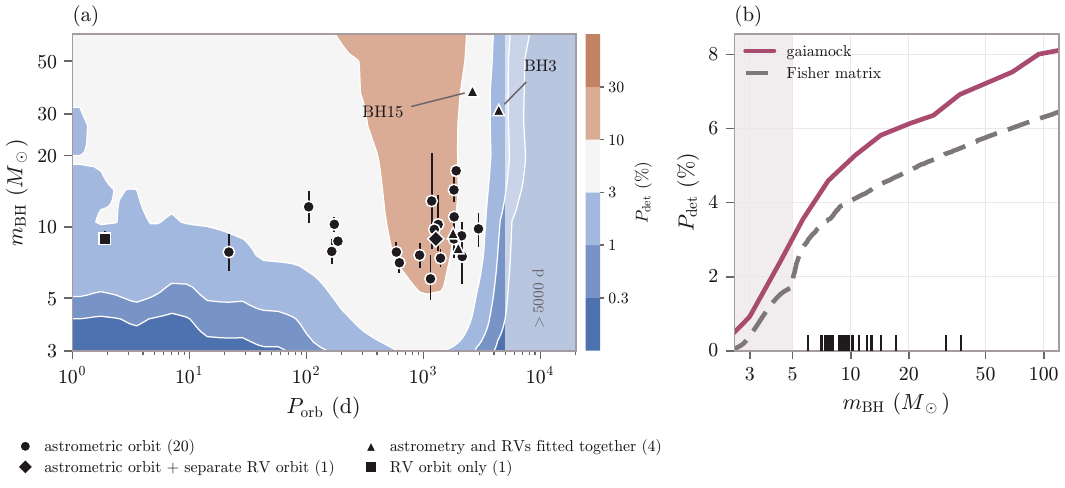}
\caption{(a) The \Nbh{} BHs in the $m_{\rm BH}$--$P_{\rm orb}$ plane. Shading: percentage of simulated BH binaries in each cell that pass our model of the DR4 selection (astrometric or spectroscopic orbit, $G \leq 19$ and the cuts of Section~\ref{sec:data}), averaged over eccentricity and over the companions, distances and sky positions of the Galaxy model. Boundaries are at 0.3, 1, 3, 10 and 30\%; the population mean (4.3\%) lies in the 3--10\% band. Periods above 5000\,d are not used. (b) The same percentage against BH mass, averaged over 1--5000\,d, for the selection function used here (solid; epoch astrometry simulated with \textsc{gaiamock}) and an analytic Fisher-matrix approximation (dashed). Both remain non-zero below 5\msun{} because the published astrometric criteria admit lighter companions (Section~\ref{sec:data}).}
\label{fig:sample}
\end{figure*}
\subsection{The DR4 catalogue of dormant black holes}
We use the \Nbh{} systems of the \gaia{} DR4 catalogue of dormant BHs \citep{gaiadr4bh}, listed in
Table~\ref{tab:sample}. Of these, \Norbital{} have astrometric orbits (solution type Orbital; BH2 also has a separate
spectroscopic solution), \Ncombined{} have orbits fitted to astrometry and radial velocities together
(AstroSpectroSB1), and one, BH4, has a spectroscopic orbit only (SB1). The BH masses range from \mobsmin{} to \mobsmax\msun{} and are used as
published, with their asymmetric uncertainties. Companion metallicities \metal{} are available for \Nmet{} systems;
the exceptions (\nomet{}) are the three whose luminous component is evolved. BH21 has a white dwarf whose low mass
points to past mass transfer, and BH6 and BH10 have hot subdwarfs; BH10 is probably associated with an X-ray
source \citep{gaiadr4bh}. The present masses of these three companions may not be their initial masses.

Candidates were
drawn from the two-body orbital solutions of DR4. Astrometric orbits were retained if their astrometric mass function $f_m$ exceeds 2\msun.\footnote{The astrometric mass function is $f_m = (a_0/\varpi)^3 P_\mathrm{orb}^{-2}$\msun{}, with the photocentre semi-major axis $a_0$ and the parallax $\varpi$ in the same angular units and the period $P_\mathrm{orb}$ in years. If the companion is dark, $a_0/\varpi$ is the semi-major axis of the luminous star's orbit in au, and Kepler's third law gives $f_m = m_\mathrm{BH}^3/(m_1+m_\mathrm{BH})^2$, where $m_1$ and $m_\mathrm{BH}$ are the masses of the luminous star and the companion BH in solar masses.} Spectroscopic orbits were required to have a significance (the semi-amplitude $K$ of the radial-velocity curve divided by its uncertainty) above 20, more than 20 good radial-velocity epochs and $G_{\rm RVS} < 13.5$, where $G_{\rm RVS}$ is the magnitude in the band of the Radial Velocity Spectrometer (RVS), and a minimum companion BH mass $m_{\mathrm {BH,\rm min}}$
above 5\msun{} and separated from the mass $m_1$ of the luminous star by the uncertainties of both,
$m_{\rm BH, min} - 3\sigma(M_{\rm BH, min}) > m_1 + 3\sigma(m_1)$. In both cases a candidate counts as secure
only if the unseen companion is more than twice as massive as the luminous star ($m_{\rm BH,min} > 2m_1$ for spectroscopic orbits), which excludes a main-sequence companion (a main-sequence star more than twice as massive as a main-sequence luminous star would outshine it). For orbits fitted to astrometry and radial velocities together, candidates with
$m_{\rm BH, min} \leq 2m_1$ or $f_m < 3$\msun{} were classified as uncertain. The candidates were then vetted with
scan-angle and bootstrap tests, radial velocities and a search for eclipses. Of 103 candidates with purely
astrometric orbits, 60 were rejected as unreliable, 5 were refuted, and 17 were classified as uncertain. Most of the
candidates classed as uncertain are luminous stars, with $m_{G,0} < 0$. The astrometric criteria thus admit companions lighter than the $\sim$5\msun{} for which the catalogue was designed: for a 1\msun{} star, $f_m > 2$\msun{} corresponds to a dark companion above \mcutone\msun{} (\mcutlo--\mcuthi\msun{} for luminous stars of 0.7--2.2\msun). We model the criteria as stated and discuss the consequences of this difference in Section~\ref{sec:lowend}.

We restrict the sample to this catalogue because its selection can be modelled robustly \citep{gaiamock}. Dormant BH candidates found by
other means are not included (e.g. the $\sim$3.6\msun{} companion of the red giant G3425 from
radial velocities and DR3 astrometry \citep{wang2024}, which the catalogue omits because its mass function is low
\citep{gaiadr4bh}: with a giant of 2.7\msun, $f_m \simeq 1.2$\msun, below the threshold of 2\msun).
Fig.~\ref{fig:sample} shows the sample together with the detection probability derived below.

\subsection{Selection function}
\label{sec:selection}
We compute the detection probability $P_{\rm det}$ with \textsc{gaiamock} \citep{gaiamock}. We inject \Ninjected{} synthetic binaries of a dark companion and a luminous star, with dark masses log-uniform over 1--150\msun, periods log-uniform over 1--$2\times10^4$\,d, eccentricities uniform over 0--0.95, isotropic orientations and random orbital phases. A model of the Galaxy sets the position of each binary and the properties of its luminous star. It has a thin and a thick disc and a stellar halo, with the disc scale heights (0.3 and 0.9\,kpc), scale length (2.6\,kpc) and relative normalisations of \citet{juric2008} and a halo density $\propto r^{-3.39}$, extends to 6\,kpc, and includes a dust layer (scale height 0.11\,kpc, 0.7\,mag\,kpc$^{-1}$ in $G$ in the plane). The luminous stars have masses of 0.5--2\msun{} drawn from ${\rm d}N/{\rm d}M \propto M^{-2.3}$; 15\% of them are giants with $M_G$ between $-0.5$ and 2.5, and the others lie on the main sequence. Each binary is observed with \gaia's scanning
law and passed through the astrometric solution cascade. It counts as detected if it would enter the catalogue
through an astrometric orbit with $\varpi/\sigma_\varpi > 7$ and $a_0/\sigma_{a_0} > 15$, a fitted mass function
above 2\msun{} and an implied dark mass of more than twice the luminous mass, or through a single-lined spectroscopic
orbit, for $G \leq 19$; \Ndetinj{} injections are detected. The cut on the mass function excludes dark companions below 3\msun{} for all but the least massive luminous stars. We therefore define the population above 3\msun, and all fractions quoted below refer to BHs above that mass.

\textsc{gaiamock} models astrometry only, and its orbit search starts at 10\,d. We add the spectroscopic channel analytically. A binary counts as detected by the RVS when $G_{\rm RVS} = G - 0.65 < 13.5$, when its minimum companion mass exceeds 5\msun{} and twice the luminous mass, and when the significance of $K$ exceeds 20 (for periods up to 4000\,d). For $n$ radial velocities of precision $\sigma_{\rm RV}$ at random phases, $K$ is measured to about $\sigma_{\rm RV}\sqrt{2/n}$, so the expected significance is $S = K\sqrt{n/2}/\sigma_{\rm RV}$; we take the detection probability as $\Phi(S - 20)$, with $\Phi$ the standard normal distribution function. We approximate the per-transit precision of \gaia{} DR3 (about 1\,km\,s$^{-1}$ for bright stars and 6\,km\,s$^{-1}$ at $G_{\rm RVS} = 12$) and assume $n = 40$ transits in the 66 months of DR4 (the catalogue requires more than 20 good epochs); a factor of two in $n$ changes $S$ by a factor of $\sqrt{2}$. The catalogue's requirement that the minimum companion mass be separated from the luminous mass by their uncertainties is not modelled. Only the spectroscopic channel detects binaries below 10\,d, such as BH4 ($P_{\rm orb} = 1.9$\,d). The \Ncombined{} systems with combined astrometric and spectroscopic orbits are treated as astrometric detections; their mass functions, of 6.7\msun{} or more, lie well above the 3\msun{} required of such solutions, and we do not model the extra constraint that radial velocities provide at the longest periods (BH3, 4400\,d).

We tabulate $P_{\rm det}(m_{\rm BH}, P_\mathrm{orb}, e)$ on $16\times28\times6$ bins equally spaced in $\ln m_{\rm BH}$ (1--150\msun), $\ln P_{\rm orb}$ (1--$2\times10^4$\,d) and $e$ (0--0.975), as the ratio of detected to injected binaries in each bin after smoothing both counts with a Gaussian kernel of 0.7 bins, and interpolate it linearly onto the grid of the selection integral (Section~\ref{sec:method}). The main table uses the full Galaxy model, dominated by disc stars; for companions with [M/H]~$< -1$ (Section~\ref{sec:metal}) we use a second table computed for the halo alone, with luminous stars of 0.6--0.9\msun, half of them giants. Detection probabilities disappear above $\sim$5000\,d, and we quote period results for 1--5000\,d only.

Appendix~\ref{app:robust} tests the sensitivity of the results to the parameters of the Galaxy model, to the thresholds, and to an analytic Fisher-matrix estimate of $P_{\rm det}$ in place of \textsc{gaiamock}.

\section{Method}
\label{sec:method}
\subsection{Hierarchical likelihood}
Each system $i$ has a measured BH mass, period and eccentricity, $\theta_i = (m_i, P_i, e_i)$. We use $\ln m_{\rm BH}$, $\ln P_{\rm orb}$ and $e$ (the logarithms suit wide ranges and roughly fractional errors; densities per unit mass follow from the Jacobian), and describe the population by a density $p(\theta\,|\,\Lambda)$ with hyperparameters $\Lambda$. A
binary with true parameters $\theta$ is detected with probability $P_{\rm det}(\theta)$, and a fraction
\begin{equation}
  \xi(\Lambda) = \int P_{\rm det}(\theta)\, p(\theta\,|\,\Lambda)\, {\rm d}\theta
\end{equation}
of the population is detected. Marginalising over the total number of systems with a logarithmic prior \citep{mandel2019}, the likelihood of the data $\{d_i\}$ of the $N$ detected systems is
\begin{equation}
  \ln \mathcal{L}(\{d_i\}\,|\,\Lambda) = \sum_{i=1}^{N} \ln \int p(d_i\,|\,\theta)\, p(\theta\,|\,\Lambda)\, {\rm d}\theta
  \;-\; N \ln \xi(\Lambda),
  \label{eq:like}
\end{equation}
where $p(d_i\,|\,\theta)$ is the likelihood of the data of system $i$. As the catalogue gives medians and uncertainties, we approximate it, as a function of $\theta$, by a split normal in mass with the published lower and upper uncertainties and normal distributions in $\ln P_{\rm orb}$ and $e$, i.e.\ we treat the published values as posteriors under flat priors. The term $-N\ln\xi$ corrects for selection by penalising populations that would lead \gaia{} to detect a different mix of systems than it did. We evaluate the integral over each measurement on deterministic nodes (64 in mass, five Gauss--Hermite nodes in each of $\ln P_{\rm orb}$ and $e$) and $\xi$ by the trapezoidal rule on a grid of 400 masses (1--150\msun) and 72 periods (1--$2\times10^4$\,d), both spaced logarithmically, and 40 eccentricities (0--0.975).
All distributions shown are $p(\theta\,|\,\Lambda)$ evaluated over
posterior draws of $\Lambda$, and we quote medians with 90\% credible intervals throughout.

\begin{table*}
\centering
\caption{Selection-corrected properties of the population of \Nbh{} BHs (medians and
90\% credible intervals; upper limits are 95th percentiles). Period
quantities are conditional on $P \leq 5000$\,d. The fiducial model is the
non-parametric one; for it, the last two columns give the value under the
second, independent set of priors and the shift of the median between the
two prior sets, in units of the width of the 90\% interval. $\dagger$:
prior-sensitive (shift above 0.25, interval wider by more than a factor of
1.5, or an upper limit only).}
\label{tab:results}
\small
\setlength{\tabcolsep}{4pt}
\begin{tabular}{lcccccc}
\hline
Quantity & fiducial & power law & power law + peak & log-normal $P$ & second priors & shift \\
\hline
$m_{5\%}$ [M$_\odot$] & $6.2^{+1.3}_{-2.7}$ & $7.10^{+0.63}_{-0.94}$ & $7.40^{+0.53}_{-0.95}$ & $7.08^{+0.71}_{-0.87}$ & $6.5^{+1.1}_{-3.0}$ & 0.10 \\
$m_{50\%}$ [M$_\odot$] & $9.01^{+0.58}_{-0.77}$ & $9.10^{+0.79}_{-0.72}$ & $8.97^{+0.82}_{-0.69}$ & $9.14^{+0.79}_{-0.76}$ & $9.03^{+0.49}_{-0.77}$ & 0.01 \\
$m_{95\%}$ [M$_\odot$] & $24^{+21}_{-11}$ & $18.4^{+9.4}_{-3.8}$ & $29^{+14}_{-14}$ & $18.2^{+7.5}_{-4.3}$ & $25^{+16}_{-12}$ & 0.01 \\
$m_{99\%}$ [M$_\odot$] & $43^{+82}_{-15}$ & $29^{+21}_{-9}$ & $39^{+16}_{-11}$ & $29^{+19}_{-9}$ & $40^{+76}_{-10}$ & 0.04 \\
$f(3$--$5\,{\rm M}_\odot)$$^\dagger$ & $<0.14$ & $<1.4\times10^{-4}$ & $<10^{-4}$ & $<10^{-4}$ & $<0.11$ & limit \\
$f(m>20\,{\rm M}_\odot)$ & $0.063^{+0.079}_{-0.043}$ & $0.039^{+0.068}_{-0.026}$ & $0.081^{+0.095}_{-0.055}$ & $0.037^{+0.057}_{-0.029}$ & $0.060^{+0.073}_{-0.040}$ & 0.02 \\
$f(30$--$40\,{\rm M}_\odot)$$^\dagger$ & $<0.062$ & $0.007^{+0.016}_{-0.005}$ & $0.031^{+0.060}_{-0.026}$ & $0.006^{+0.013}_{-0.005}$ & $<0.070$ & limit \\
$\langle m\rangle$ [M$_\odot$] & $10.9^{+3.7}_{-1.7}$ & $10.5^{+2.1}_{-1.1}$ & $11.4^{+3.1}_{-1.7}$ & $10.6^{+1.7}_{-1.2}$ & $10.9^{+3.2}_{-1.6}$ & 0.00 \\
$f(e<0.1)$$^\dagger$ & $0.107^{+0.073}_{-0.034}$ & $0.142^{+0.097}_{-0.076}$ & $0.14^{+0.10}_{-0.07}$ & $0.14^{+0.10}_{-0.07}$ & $0.103^{+0.038}_{-0.024}$ & 0.04 \\
$f(e>0.8)$ & $0.175^{+0.060}_{-0.072}$ & $0.156^{+0.054}_{-0.039}$ & $0.157^{+0.053}_{-0.040}$ & $0.158^{+0.050}_{-0.042}$ & $0.179^{+0.054}_{-0.052}$ & 0.03 \\
$e_{50\%}$ & $0.484^{+0.090}_{-0.085}$ & $0.43^{+0.11}_{-0.11}$ & $0.44^{+0.11}_{-0.11}$ & $0.44^{+0.10}_{-0.12}$ & $0.489^{+0.079}_{-0.073}$ & 0.03 \\
$P_{50\%}$ [d] & $1140^{+820}_{-950}$ & $1020^{+750}_{-600}$ & $1060^{+710}_{-600}$ & $504^{+410}_{-290}$ & $1040^{+860}_{-880}$ & 0.06 \\
$f(P<100\,{\rm d})$ & $0.23^{+0.20}_{-0.13}$ & $0.17^{+0.14}_{-0.10}$ & $0.16^{+0.14}_{-0.09}$ & $0.25^{+0.14}_{-0.13}$ & $0.25^{+0.20}_{-0.14}$ & 0.05 \\
$f(2000<P<5000\,{\rm d})$ & $0.33^{+0.16}_{-0.14}$ & $0.33^{+0.13}_{-0.11}$ & $0.34^{+0.12}_{-0.11}$ & $0.214^{+0.076}_{-0.066}$ & $0.32^{+0.16}_{-0.14}$ & 0.04 \\
\hline
\end{tabular}
\end{table*}

\subsection{Population models}

All our models are separable, $p(\theta\,|\,\Lambda) = p(m_{\rm BH})\,p(\ln P_{\rm orb})\,p(e)$, over 1--$2\times10^4$\,d and $0 \leq e \leq 0.975$, with the mass distribution defined above 3\msun{} (Section~\ref{sec:selection}). Our fiducial model is non-parametric: each distribution is piecewise constant on bins of width 0.15 in $\ln m_{\rm BH}$ (3--150\msun), 0.5 in $\ln P_{\rm orb}$ and 0.1 in $e$, and the logarithms of the bin heights follow a Gaussian random walk, $h_k = h_{k-1} + s\,\Delta_k^{1/2} z_k$, with $z_k \sim \mathcal{N}(0,1)$ and $\Delta_k$ the distance between neighbouring bin centres. The strength $s$, one for each of $m_{\rm BH}$, $P_{\rm orb}$ and $e$, has a half-normal prior of scale 2 and is fitted, so that the data set the smoothness. The three distributions are independent of one another; Appendix~\ref{app:robust} tests this assumption. Flexible models of this kind are used for the GW population \citep[e.g.][]{callister2024, heinzel2025}.

Three parametric models are used for comparison. The first is a power law with a smooth low-mass turn-on,
\begin{equation}
  p(m) \propto m^{-\alpha}\, S(m\,|\,m_{\rm min},\delta_m) \qquad (m \leq m_{\rm max}),
  \label{eq:pl}
\end{equation}
where $S = \{1 + \exp[\delta_m/m' + \delta_m/(m'-\delta_m)]\}^{-1}$ rises from zero to one for $0 < m' = m - m_{\rm min} < \delta_m$ \citep{talbot2018}, combined with $p(\ln P) \propto P^{\beta}$ and $p(e) \propto e^{\eta}$. The second adds a Gaussian peak, $p(m) \propto [(1-\lambda)\,p_{\rm PL}(m) + \lambda\,\mathcal{N}(m\,|\,\mu,\sigma)]\,S(m\,|\,m_{\rm min},\delta_m)$, with $p_{\rm PL}$ the power law normalised between $m_{\rm min}$ and $m_{\rm max}$. The third has a log-normal period distribution. Appendix~\ref{app:priors} lists all priors. For comparison with GWs we add the primary-mass models of the LVK with their own priors (Section~\ref{sec:lvk}); we do not adopt them as our main parametric models, because the \gaia{} data constrain few of their additional parameters. For the comparison with stellar evolution we use fixed single-star mass spectra (Section~\ref{sec:theory}).


The non-parametric model is sampled with NUTS \citep{hoffman2014} in \textsc{NumPyro} \citep{phan2019}, and the
parametric models with nested sampling in \textsc{dynesty} \citep{speagle2020}, which also yields their evidence.
When the mass spectrum is fixed, the likelihood~(\ref{eq:like}) reduces to an integral over the orbital parameters
that we evaluate by Gauss--Legendre quadrature.

\subsection{Model checking}
\label{sec:checks}
With \Nbh{} systems, apparent features can be driven by the prior, by the choice of model, or by one or two objects \citep[a mis-specified population model biases hierarchical inference;][]{biscoveanu2022}. Every fit is repeated under a second, independent set of priors; Table~\ref{tab:results}
lists both values and Appendix~\ref{app:priors} lists all priors and posteriors.
Posterior predictive checks \citep{romeroshaw2022ppc, miller2026ppc} compare the observed sample with catalogues of the same size drawn from the fitted population through the selection function; the $p$-value of a test statistic is the fraction of simulated catalogues at least as extreme as the data. We test the numbers of systems per bin of mass, period and eccentricity, the heaviest and lightest masses and the median period and eccentricity (Appendix~\ref{app:robust}), and the numbers of BHs in the mass ranges of Sections~\ref{sec:peak}, \ref{sec:heavy} and \ref{sec:gwshape}.

We also repeat the analysis without BH3, without BH15 and without both, without the three systems that have a
white dwarf or subdwarf companion, and with different selection functions (Appendix~\ref{app:robust}). We quote Bayes factors as
supporting information only, because they depend on the prior ranges and we have not calibrated their behaviour for
samples of this size with mock catalogues. We regard a feature as established only if it does not hinge on a single one of
these choices.

\section{Results}
\label{sec:results}
\begin{figure*}
\centering
\includegraphics[width=\textwidth]{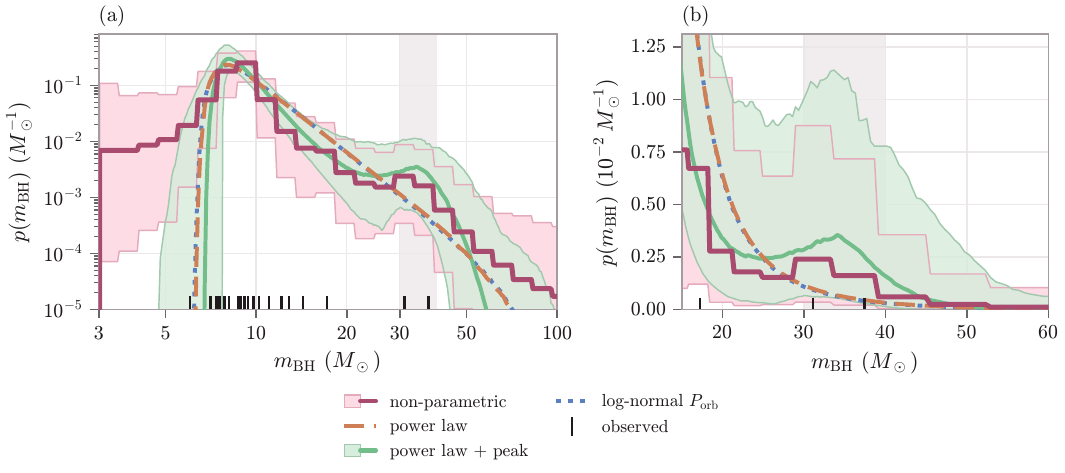}
\caption{Inferred BH mass distribution, corrected for selection. (a) All four models on a logarithmic scale (lines:
medians; bands: 90\% intervals of the non-parametric model and of the power law with a peak; ticks: observed masses).
The non-parametric model is piecewise constant in $\ln m$ and is drawn as the mean density of each bin. (b) The tail
above 15\msun{} on a linear scale; the grey strip marks 30--40\msun.}
\label{fig:mass}
\end{figure*}

\subsection{The mass spectrum}
\label{sec:mass}
Fig.~\ref{fig:mass} depicts and Table~\ref{tab:results} lists the inferred mass distribution of the \gaia{} BHs. The mass distribution
rises steeply between 5 and 8\msun{} and declines towards higher masses. Half of the BHs are lighter than
$\mmed{}$\msun{} and 95\% are lighter than $\mninetyfive{}$\msun; a fraction $\fabovetwenty{}$ is heavier than
20\msun. A power law with a smooth turn-on (equation~\ref{eq:pl}) describes the same data with a slope $\alpha = \plalpha{}$ above
$\plmmin{}$\msun, while its upper cut-off is unconstrained. The non-parametric and parametric models agree on the
median (the power law gives $\plmmed{}$\msun). They differ most, though within the uncertainties, in the tail. The single
power law is steep enough to leave little room for the two heaviest BHs and has a 95th percentile of
$\plmninetyfive{}$\msun. The more flexible models place a few percent of the population above 30\msun{}
(Section~\ref{sec:heavy}).

The correction for selection effects is modest in mass. Without the correction, the median would be $\mmednosel{}$\msun{} and the fraction above 20\msun{} would be $\fabovetwentynosel{}$. Once the BH outweighs its companion by a wide
margin, the photocentre orbit at a fixed period
grows only as $M_{\rm BH}^{1/3}$, the distance to which a system is found is set mainly by the parallax
precision \citep{gaiadr4bh}, and the detection probability varies by about a factor of two between 5 and 30\msun{} (Fig.~\ref{fig:sample}b). For the same reason, the mass spectrum depends little on how the selection function
is computed (Appendix~\ref{app:robust}). Catalogues simulated from the fitted population reproduce the observed
numbers of systems per bin of mass, period and eccentricity (Fig.~\ref{fig:ppc}).

\subsection{A concentration near 8\msun}
\label{sec:peak}
\begin{figure*}
\centering
\includegraphics[width=\textwidth]{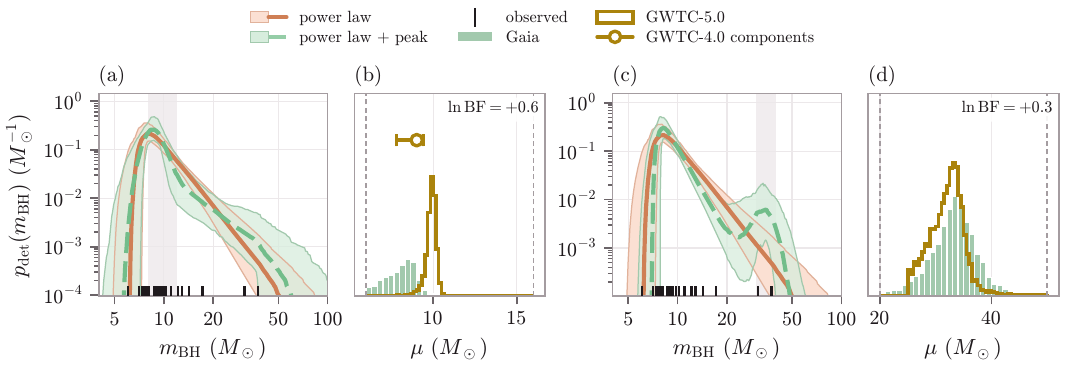}
\caption{Tests for features near 10\msun{} (a, b) and at \wthirtyfive\msun{} (c, d). (a, c) Mass distribution after selection for a power law with a smooth turn-on (orange; same fit in both panels) and with an added Gaussian peak (green, dashed) restricted to \mupriorten\msun{} in (a) and \mupriorthirtyfive\msun{} in (c). Bands are 90\% intervals, ticks the observed masses and grey strips the ranges compared in the text. (b, d) Posterior of the peak location for the \gaia{} BHs (green) and the corresponding GWTC-5.0 feature (gold outline). The gold point in (b) is the peak of the GWTC-4.0 component-mass distribution, with its 90\% interval \citep{lvk2025gwtc4pop}. Dashed vertical lines mark the prior range; $\ln{\rm BF}$ compares the models with and without a peak.}
\label{fig:peaks}
\end{figure*}
19 of the \Nbh{} BHs have masses between 7 and 12\msun. Since the primary masses of merging BHs peak near
10\msun, we ask whether the \gaia{} masses require a comparable feature. We compare the power law with a smooth
turn-on to the same model with an additional Gaussian peak whose location is restricted to
\mupriorten\msun{} (Fig.~\ref{fig:peaks}a). The smooth model predicts \predten{} (\predloten--\predhiten) systems at
\wten\msun, where \nobsten{} are observed ($p = \pbumpten{}$), and the Bayes factor of the model with the peak against the power law alone is $\ln{\rm BF} = \lnBFten{}$. An additional peak is not required, but is not excluded either \citep[cf.][who find $\ln B = 2.0$ in favour of two peaks for 24 of the systems]{vijaykumar2026}. A turn-on near \edgeround\msun{} followed by a steep decline is itself a narrow concentration, and with
\Nbh{} systems the two descriptions cannot be distinguished. This restricted fit is distinct from the `power law +
peak' model of Tables~\ref{tab:results} and \ref{tab:models}, whose peak may lie anywhere between $4$ and $80$\msun{}
and whose location, $\plpmu{}$\msun, the data does not determine.

If a Gaussian peak near 10\msun{} is included, it lies at $\muten{}$\msun{} and contains between \peakfraclo{} and
\peakfrachi\% of the BHs (Fig.~\ref{fig:peaks}b). Section~\ref{sec:features} compares this location with that of the GW peak. The \gaia{} concentration is close to the dominant component, $8.2\pm0.5$\msun, of the BHs with electromagnetic mass measurements \citep{nambena2026}, a sample that includes dormant BHs and so is not fully independent of ours, and to the $7.8\pm1.2$\msun{} of BHs in low-mass X-ray binaries \citep{ozel2010}. The catalogue paper itself notes that the published masses are most frequently 8--10\msun{} \citep{gaiadr4bh}.


\subsection{The low-mass end}
\label{sec:lowend}
The lightest BH in the catalogue, BH13, has \mobsmin\msun{}, and is the only detection below 7\msun{}. The detection probability at 6\msun{} is only slightly lower than at 8\msun{} (Fig.~\ref{fig:sample}b). The power law has its low-mass edge at $\plmmin{}$\msun, in agreement with the $\lvkmmin{}$\msun{} of the GWTC-5.0 primary-mass model, although the binary-BH result below $\sim$8\msun{} is shaped by the restriction of the GW sample to component masses above $\sim$3\msun{} \citep{lvk2025gwtc4pop, lvk2026gwtc5pop}. The 5th percentile of the non-parametric distribution, $\mfive{}$\msun{}, depends on the prior, which sets the lowest bins.

Under the published astrometric criteria, dark components of \mcutone--5\msun{} around solar-type stars could enter the catalogue, albeit with low probability (Fig.~\ref{fig:sample}b). However, none has been recorded, which may imply that fewer than \fgapULpct\% of BHs above 3\msun{} lie at 3--5\msun{} (95\% upper limit; \fgapULalt{} with the alternative smoothness prior, \fgapULcoarse{} with bins twice as wide, and \fgapULsello--\fgapULselhi{} across the selection functions of Appendix~\ref{app:robust}).

The spectroscopic channel is cut at $\sim5$\msun{} \citep{gaiadr4bh}, and hence the absence of lower-mass BHs in this channel is not informative for probing the low-mass edge of the BH mass spectrum. \ifdefined\mcutmmin With a selection function set to zero below 5\msun, so that the population is defined above $\sim$5\msun, the low-mass edge of the power law becomes $\mcutmmin{}$\msun\ifdefined\mcutmmed, the median of the non-parametric distribution $\mcutmmed{}$\msun \fi\ifdefined\mcutfaboveand the fraction of BHs above 20\msun{} $\mcutfabove{}$\fi, all within the uncertainties of the values above, so a threshold at 5\msun{} does not artificially produce the concentration at 7--10\msun.\fi

\subsection{The two heaviest black holes: BH3 and BH15}
\label{sec:heavy}
\Nheavyword{}, \heavylist{}, have masses of \wthirtyfive\msun, where the GW mass spectrum has a feature. The power law fitted to the full sample predicts \predthirtyfive{} (\predlothirtyfive--\predhithirtyfive) systems in this range, and \nobsthirtyfive{} are observed ($p = \pbumpthirtyfive{}$). The evidence for an excess beyond this remains weak. With either system removed, the excess over the refitted power law is no longer significant ($p = \pexcessnoBHthree{}$ without BH3 and $\pexcessnoBHfifteen{}$ without BH15). A Gaussian peak at \mupriorthirtyfive\msun{} is not preferred ($\ln{\rm BF} = \lnBFthirtyfive{}$; Fig.~\ref{fig:peaks}c), and in the non-parametric model the fraction at \wthirtyfive\msun{} is only an upper limit ($< \fthirtyfortyUL{}$). If a peak is included, it lies at $\muthirtyfive{}$\msun, where the default GWTC-5.0 model has its second Gaussian component ($\lvkmutwo{}$\msun), but its posterior fills a large part of the allowed range (Fig.~\ref{fig:peaks}d). GWTC-5.0 itself describes the feature near 35\msun{} as a change of slope rather than a local peak \citep{lvk2026gwtc5pop}. Two systems cannot distinguish a pile-up, such as the one proposed below the pair-instability gap \citep[e.g.][]{talbot2018}, from the tail of a broader distribution, hence we do not claim a feature at these masses. However, BH3 and BH15 do show that a single power law set by the bulk of the sample is too steep. The population has a high-mass tail, and both of its known members have metal-poor companions, which is of interest for stellar evolution (Section~\ref{sec:metal}).

\subsection{Periods and eccentricities}
\label{sec:pe}
The orbital distributions are fitted jointly with the mass spectrum (Table~\ref{tab:results}), and catalogues drawn from the fitted population reproduce the observed numbers of systems per bin of period and eccentricity (Fig.~\ref{fig:ppc}). Within 1--5000\,d, the number of systems per logarithmic interval of period increases towards long periods in all our models (for the power law, $p(\ln P_{\rm orb}) \propto P_{\rm orb}^{\beta}$ with $\beta = \plbeta{}$), but the median period is not robust: it is $\Pmed{}$\,d for the non-parametric model, ranges from \Pmedparlo{} to \Pmedparhi\,d among the parametric models, and shifts to $\Pmedfisher{}$\,d with the Fisher-matrix selection function and to $\Pmedalow{}$\,d if the threshold on $a_0/\sigma_{a_0}$ is halved. We therefore do not interpret the period distribution further. The eccentricities are better determined. The median is $\emed{}$, a fraction $\fecc{}$ of the orbits have $e > 0.8$ and $\fcirc{}$ have $e < 0.1$, and the distribution is broader and less eccentric than thermal, $f(e) = 2e$, for which the median would be 0.71. Such eccentricities constrain natal kicks \citep{mapelli2026} and formation channels: \citet{marinpina2026dr4} find eccentricity to be the main discriminant between cluster and isolated origins. A selection-corrected comparison with these models is left to future work.

\section{Comparison with merging black holes}
\label{sec:lvk}
\subsection{Feature-by-feature}
\label{sec:features}
\begin{figure}
\centering
\includegraphics[width=0.9\dimexpr\onecol\relax]{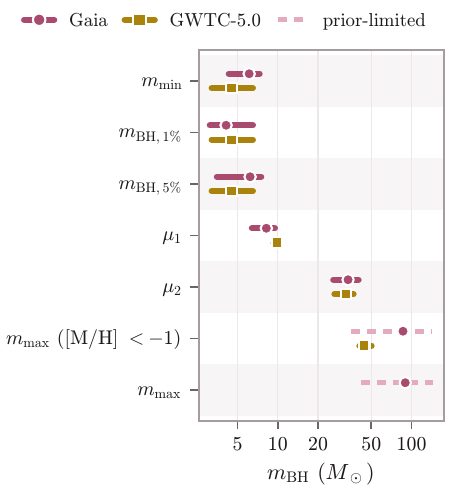}
\caption{Mass-spectrum features of the \gaia{} BHs (pink circles) and GWTC-5.0 (gold squares): medians with 90\% intervals. $m_{\rm min}$ is the lower edge of the power law (\gaia) and of the primary-mass model (GW); the 1st and 5th percentiles of the non-parametric \gaia{} distribution, $m_{{\rm BH},1\%}$ and $m_{{\rm BH},5\%}$, are compared with the same GW edge. $\mu_1$ and $\mu_2$ are the peak locations (Fig.~\ref{fig:peaks}; the Gaussian components of the GW model). $m_{\rm max}$ ([M/H] $< -1$) is the maximum mass at low metallicity (Section~\ref{sec:metal}), against the GW pair-instability edge \citep{antonini2026}, and $m_{\rm max}$ the maximum of the power law fitted to all \gaia{} BHs. Dashed bars are prior-dominated.}
\label{fig:gw}
\end{figure}
Fig.~\ref{fig:gw} compares the features of the \gaia{} and GW mass spectra. The GW values are medians and 90\% intervals that we computed from the hyper-posterior samples of the default GWTC-5.0
model in the public data release \citep{lvk2026gwtc5data}. The low-mass edges agree within GW
uncertainties, with $\plmmin{}$\msun{} for the \gaia{} power law against $\lvkmmin{}$\msun{} for the GW primary
masses. The 1st and 5th percentiles of the non-parametric \gaia{} distribution fall in the same range; the caveats of Section~\ref{sec:lowend} apply to both sides of this comparison.

If a Gaussian peak near 10\msun{} is added to the \gaia{} power law (Section~\ref{sec:peak}), it lies at $\muten{}$\msun, against $\lvkmuone{}$\msun{} for the first peak of the GWTC-5.0 primary-mass distribution; the two locations differ by $\dmuten{}$\msun. \ifdefined\ppeaktenlower The \gaia{} location is the lower one with a probability of $\ppeaktenlower$ (\sigpeakten$\,\sigma$, one-sided).\fi We interpret this difference as indicative only. The two numbers are parameters of different models, a power law that turns on near \edgeround\msun{} for the \gaia{} BHs and a broken power law with two peaks and a tapered edge at $\lvkmmin{}$\msun{} for the merging BHs, and the \gaia{} data do not require the component whose location is compared. \ifdefined\modepl The mass function of the \gaia{} power law, per unit mass, is highest at $\modepl{}$\msun, and that of the GWTC-5.0 primary masses at $\modegwprim{}$\msun; the \gaia{} value is the lower one with a probability of $\pmodeplprim$\ifgwsecdone\ifdefined\pmodeplsec, and of $\pmodeplsec$ against the $\modegwsec{}$\msun{} of the secondary masses (Section~\ref{sec:gwshape})\fi\fi. This comparison holds only within the power-law form, in which the maximum follows from the turn-on; the non-parametric model, with mass bins 16\% wide, cannot resolve an offset of this size. \fi A comparison that does not rely on a peak is made in Section~\ref{sec:gwshape}. Near 35\msun{} the locations coincide, although the \gaia{} value rests on two systems (Section~\ref{sec:heavy}). The upper end of the \gaia{} spectrum remains
unconstrained. Both the maximum mass of the power law and the maximum mass at low metallicity
(Section~\ref{sec:metal}) have posteriors that fill their priors, due to small number statistics. They are therefore not interpreted as evidence for or against the lower
edge of the pair-instability gap, which GW data place at $44.3^{+5.9}_{-3.5}$\msun{} \citep{antonini2026}.
\citet{marinpina2026dr4} obtain $43.7^{+7.1}_{-6.3}$\msun{} from our same catalogue with a weakly modelled truncation-point estimator \citep{robson1964} \footnote{The estimator assumes a hard cut-off with a flat, non-zero mass function below it, unlike our models.}.

\subsection{The \gaia{} black holes described with the LVK models}
\begin{figure*}
\centering
\includegraphics[width=\textwidth]{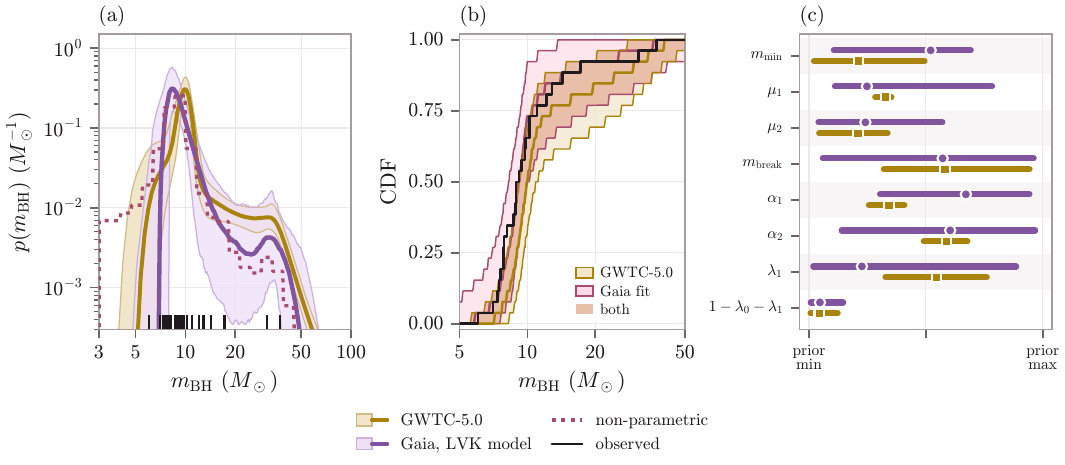}
\caption{The \gaia{} BHs fitted with the models used for merging BHs. (a) The default GWTC-4.0/5.0 model, a broken power law with two peaks, fitted to GWTC-5.0 (gold, 90\% interval) and, with the same priors, to the \gaia{} BHs (purple); the dotted line is the non-parametric \gaia{} result. (b) Cumulative distribution of the observed BH masses (black) and of simulated catalogues of \Nbh{} detected BHs drawn from the GWTC-5.0 primary-mass distribution (gold; GW curves weighted by their evidence) and from the non-parametric \gaia{} fit (pink). Bands are 90\% ranges and lines the medians.
(c) Parameters of the model in (a) (Section~\ref{sec:lvk}), each scaled to its LVK prior range, for the \gaia{} BHs (purple circles) and GWTC-5.0 (gold squares). A bar spanning most of its row marks a parameter that remains unconstrained.}
\label{fig:lvk}
\end{figure*}
We fit the \gaia{} BHs with the primary-mass models of the LVK merging BHs. The
default model of GWTC-4.0 and GWTC-5.0 is a broken power law with two Gaussian peaks, tapered at its low-mass edge
\citep{callister2024, lvk2025gwtc4pop, lvk2026gwtc5pop}:
\begin{multline}
  p(m) \propto \big[\lambda_0\, P_{\rm BP}(m) + \lambda_1\, \mathcal{N}_{\rm lt}(m\,|\,\mu_1,\sigma_1) \\
  + (1-\lambda_0-\lambda_1)\, \mathcal{N}_{\rm lt}(m\,|\,\mu_2,\sigma_2)\big]\, S(m\,|\,m_{\rm min},\delta_m),
\end{multline}
where $P_{\rm BP}$ has slope $-\alpha_1$ below and $-\alpha_2$ above a break mass $m_{\rm break}$, the peaks are
truncated below $m_{\rm min}$, and $S$ rises smoothly from zero at $m_{\rm min}$ to one at $m_{\rm min}+\delta_m$. We adopt the GWTC-5.0 priors (the ranges allowed before their analysis, not the constraints from the GW data), with three restrictions, within all of which the GWTC-5.0 posterior lies: (i) peak widths $\sigma_1 \geq 0.5$ and $\sigma_2 \geq 1$\msun, since narrower peaks are resolved neither by our mass quadrature nor by the \gaia{} mass uncertainties; (ii) a first peak above the low-mass edge ($\mu_1 > m_{\rm min}$), since a Gaussian centred below $m_{\rm min}$ and truncated there would be a spike at $m_{\rm min}$ too narrow to resolve; and (iii) $m \leq 150$\msun, the upper end of our mass grid (Section~\ref{sec:method}). Our implementation reproduces the released GWTC-5.0 curves (Appendix~\ref{app:robust}). We
also fit the default model of GWTC-3, a power law with one Gaussian peak confined to 20--50\msun{}
\citep{talbot2018, lvk2023pop}, with the GWTC-3 priors. Both use the same orbital models as our own parametric fits.

The \gaia{} data constrain \bpmeas{} of the default model; \bpprlim{} remain prior-limited (Fig.~\ref{fig:lvk}a,c).
Where both data sets constrain a parameter, the values agree. The low-mass edge is $m_{\rm min} = \bpmmin{}$\msun{}
for the \gaia{} BHs and $\lvkmmin{}$\msun{} for GWTC-5.0, and the first peak lies at $\bpmuone{}$ and
$\lvkmuone{}$\msun, respectively. Relative to the single power law the default model has
$\ln{\rm BF} = \lnBFbptwop{} \pm \lnBFbptwoperr{}$ ($\lnBFbptwopalt{}$ under the alternative priors) and the GWTC-3
model $\ln{\rm BF} = \lnBFplplvk{}$ ($\lnBFplplvkalt{}$). The \gaia{} BHs neither need nor exclude the additional
structure that the GW sample requires.

\subsection{The GW mass spectrum as a description of the \gaia{} masses}
\label{sec:gwshape}
\begin{figure*}
\centering
\includegraphics[width=\textwidth]{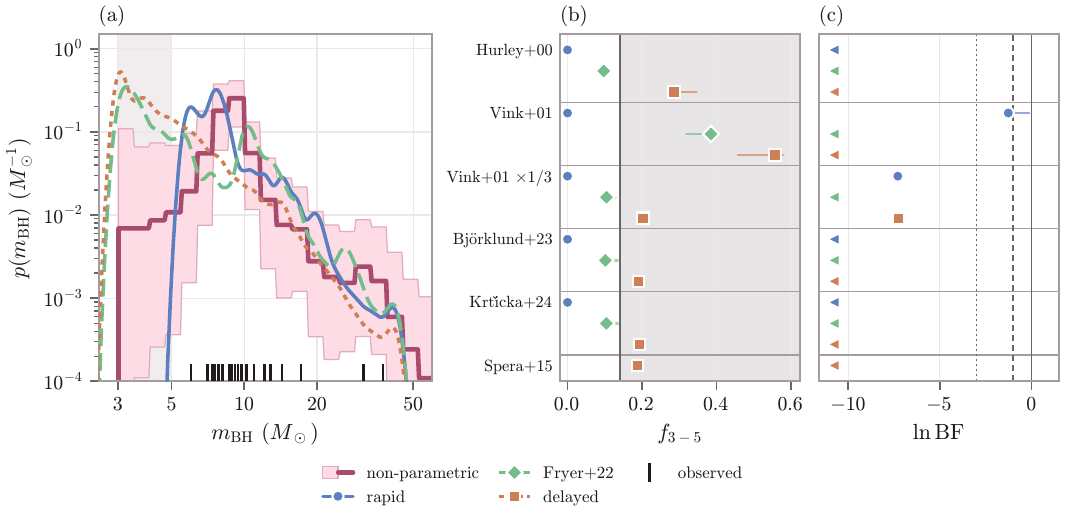}
\caption{The \gaia{} BHs compared with single-star evolution (\textsc{cosmic}; IMF-weighted mixture over the
companions' metallicities). (a) Inferred \gaia{} mass distribution (pink, 90\% interval) and the three supernova
engines for the winds of \citet{vink2001}; the grey strip marks 3--5\msun. (b) Fraction of BHs at 3--5\msun{} for
each prescription (marker: default mixture; bar: range over mixtures). The shaded region lies above the 95\% upper
limit that follows if the published astrometric criteria are taken at face value (Section~\ref{sec:lowend}). (c)
Evidence of each fixed spectrum relative to the best-fitted model (marker: default; bar: range over versions of the
spectrum); dashed and dotted lines mark $\ln{\rm BF} = -1$ and $-3$, and left-pointing markers depict values below $-10$.}
\label{fig:theory}
\end{figure*}
A more direct test is whether the \gaia{} BHs could have been drawn from the GW mass distribution itself. We take the GWTC-5.0 primary-mass distribution as the \gaia{} mass spectrum and fit only the orbital distributions. Each of the $K = \gwK{}$ hyper-posterior samples of the LVK release defines a mass spectrum $p_k(m)$, for which we compute the evidence $Z_k$ of the \gaia{} data by quadrature over the orbital hyperparameters. The evidence of the GW distribution is their mean, $\sum_k Z_k/K$, so that the GW posterior serves as the prior on the mass spectrum. Relative to the best of our fitted models (\freebest), the GW distribution has $\ln{\rm BF} = \lnBFgwshape{} \pm \lnBFgwshapeerr{}$ ($\lnBFgwshapealt{}$ under the alternative priors): it is not disfavoured, and under the main priors it is weakly favoured.

The evidence alone gives a favourable picture, for two reasons. It is an average over the GW curves, dominated by the few that best match the \gaia{} masses: the effective number of curves, $(\sum_k Z_k)^2/\sum_k Z_k^2$, is \gwkeff{} of \gwK. And the evidence of each fitted model includes a penalty for its free parameters, the Occam factor, whose size depends on their prior ranges, whereas the GW distribution has no free parameters in mass. Predictive checks are more informative
(Fig.~\ref{fig:lvk}b). We draw catalogues from the GW curves weighted by their evidence, so that the
curves which match the \gaia{} masses best dominate; in them the first peak lies lower and is wider than in the GW
posterior as a whole.  
After the \gaia{} detection probability is applied, a sample of \Nbh{} drawn from these best-matching curves
contains \gwpredlow{} (\gwpredlowlo--\gwpredlowhi) BHs at 5--\gwlowedge\msun, where \obslow{} are observed.
Above 20\msun{} they predict \gwpredtwenty{} (\gwpredtwentylo--\gwpredtwentyhi), where \obstwenty{} are observed
(the probability of finding \pgwtwentyword{} is \pgwtwenty), and the bins between agree. The GW primary masses
are therefore heavier than the \gaia{} BHs, most visibly at the low-mass end, and with the expected sign but without
significance in the tail.

Six of the eight
observed BHs below \gwlowedge\msun, the upper edge of the lowest mass bin of Fig.~\ref{fig:lvk}b, have published masses of 7.4--7.9\msun{} and lie within one standard deviation of that edge. The GW distribution in turn places many BHs just above the edge, some of which measurement errors would move below it.
\ifdefined\pgwerrlow
When each simulated mass is scattered by a log-normal error  (relative size drawn from the observed
systems), the curves predict \gwerrpredlow{} (\gwerrpredlowlo--\gwerrpredlowhi) published masses at
5--\gwlowedge\msun, and \obslow{} or more occur in a fraction $\pgwerrlow$ of the simulated catalogues.
\else
We have not folded the errors into the prediction, and quote no significance.
\fi
Additionally, this is the mass range in which the LVK regard their binary-BH results as uncertain
(Section~\ref{sec:lowend}).

The comparison in the tail depends on the two heaviest BHs. Against the power law fitted to the corresponding
sample, the GW distribution has $\ln{\rm BF} = \lnBFgwnoBHthree{}$ without BH3, $\lnBFgwnoBHfifteen{}$ without BH15
and $\lnBFgwnoheavy{}$ without both, because it predicts heavy BHs that those samples do not contain; removing the
three systems with a white dwarf or subdwarf companion, or the spectroscopic binary, changes little
($\lnBFgwnoWD{}$ and $\lnBFgworbits{}$).

A \gaia{} system contributes its only BH, whereas the primary is the
heavier BH of each merging pair. The default GWTC-5.0 model also
specifies the secondary masses, through $p(q\,|\,m_1) \propto
q^{\beta_q}\, S(q m_1\,|\,m_{2,\rm low}, \delta_{m,2})$ with
$q = m_2/m_1 \leq 1$ \citep{lvk2026gwtc5pop}, so from each
hyper-posterior sample we derive the distributions of the secondary
masses and of both components (the mean of the two). These peak at
$\modegwsec{}$ and $\modegwcomp{}$\msun, against $\modegwprim{}$\msun{}
for the primaries, with $\ln{\rm BF} = \lnBFgwsec{}$ and
$\lnBFgwcomp{}$ relative to the fitted power law ($\lnBFgwshapepl{}$
for the primaries). With measurement errors they predict
\gwsecpredlow{} (\gwsecpredlowlo--\gwsecpredlowhi) and \gwcomppredlow{}
(\gwcomppredlowlo--\gwcomppredlowhi) BHs at 5--\gwlowedge\msun, and
\obslow{} or more occur in fractions $\pgwseclow$ and $\pgwcomplow$ of
the simulated catalogues, against $\pgwerrlow$ for the primaries. The
shortfall below \gwlowedge\msun{} is therefore specific to the primary
masses. Both components together pass the test although their peak lies
close to that of the primaries, so the difference is in the number of
BHs below \gwlowedge\msun, not in the position of the peak
(Section~\ref{sec:features}).

We return to the possible origins of the difference in
Section~\ref{sec:whylower}.

\section{Comparison with single-star models}
\label{sec:theory}
\begin{figure*}
\centering
\includegraphics[width=\textwidth]{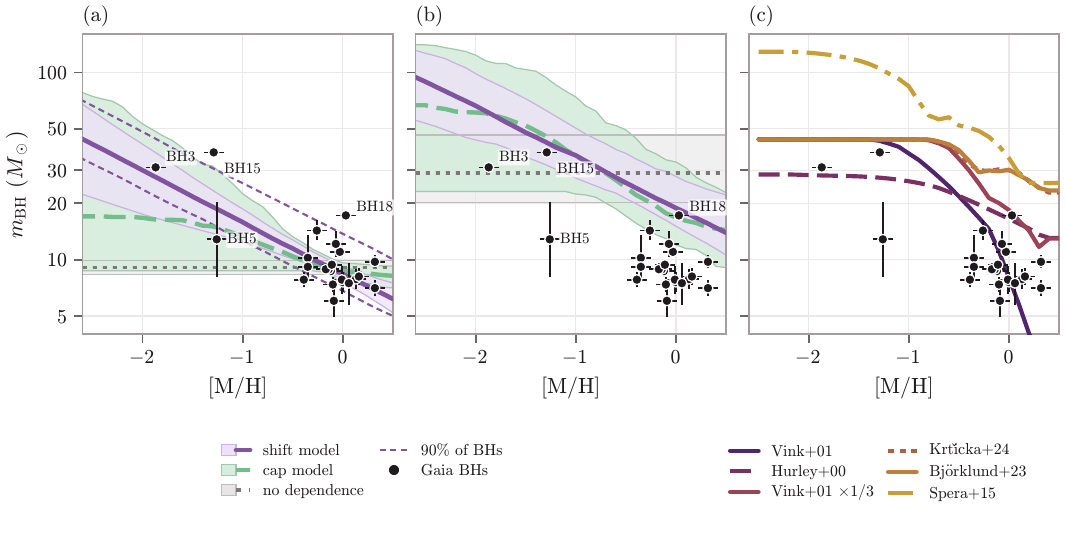}
\caption{BH mass against companion metallicity, [M/H] as listed in the catalogue. (a) Median of the selection-corrected $p(m_{\rm BH}\,|\,{\rm [M/H]})$ for the shift model (solid), the cap model (dashed) and no metallicity dependence (dotted). Bands are 90\% intervals on the median, not the spread of masses; thin dashed lines are the 5th and 95th percentiles of the shift model. Points are the 23 BHs with measured [M/H]. (b) As (a), for the 99th percentile. (c) Maximum BH mass from a single star for each wind prescription; darker lines have stronger winds at solar metallicity. The single-star curves use $Z = 0.014 \times 10^{\rm [M/H]}$, with no correction for $\alpha$-enhancement (Section~\ref{sec:metal}).}
\label{fig:metal}
\end{figure*}
We compute the mass functions of BHs formed by single stars with \textsc{cosmic}
\citep[version 4.3.4;][]{breivik2020}: SSE tracks \citep{hurley2000} for zero-age masses of 8--150\msun, and 
a \citet{kroupa2001} initial mass function (IMF).
The hot-star winds follow one of the five prescriptions:
\citealt{hurley2000}, \citealt{vink2001}, \citealt{bjorklund2023},  \citealt{krticka2024}, or the rates of
\citealt{vink2001} divided by three\footnote{Roughly the factor by which more recent predictions fall below them; \citealt{bjorklund2023}}. We use either the rapid or delayed supernova engines of
\citet{fryer2012}, or of \citet{fryer2022}. Pulsational pair-instability mass loss follows
\citet{marchant2019}; for luminous blue variables and helium stars we keep the
defaults of \textsc{cosmic}. We add the fitting formulae of \citet{spera2015}, which summarise the \textsc{sevn} code with
\textsc{parsec} tracks \citep[see][for its current version]{iorio2023}. Each mass function is a mixture over the metallicities of the observed
companions, with each companion down-weighted by its detection fraction (weights of \thwlo--\thwhi{} times equal),
and is smoothed by 5\% in mass. We use each mixture as a fixed mass spectrum, fit the orbital distributions, and
compute the evidence relative to the best fitted model (Table~\ref{tab:theory}). Binary interaction is not included;
hence the spectra act as references for the shape of the mass function.

Only \Nthviable{} of the \Nth{} spectra is comparable with the fitted models: \thbest{}, with
$\ln{\rm BF} = \lnBFthbest{}$ ($\lnBFthbestlo{}$ to $\lnBFthbesthi{}$ for an equal-weight mixture or twice the
smoothing). Of the others, \Nthexcl{} give no support to at least one observed BH, since the winds of
\citet{hurley2000} leave no BH as heavy as BH15 at any metallicity of the mixture, and \Nthdis{} are disfavoured by
$\ln{\rm BF} < -3$ (Fig.~\ref{fig:theory}c). 

Amongst the rapid-engine spectra, the winds of \citet{vink2001} give a
median BH mass of 7.8\msun, slightly below the 90\% interval of the inferred median. 
The weaker winds of
\citet{bjorklund2023} and \citet{krticka2024}, or those of \citet{vink2001} reduced by a factor of three, leave
single stars of near-solar metallicity with BHs of 12--14\msun{} on average, heavier than the bulk of the \gaia{}
BHs. Taken alone this favours strong winds at near-solar metallicity. But
stripping in a binary removes mass from the progenitor just as winds do, and
the single-star models contain no binaries. The data therefore fixes how much
mass the progenitors lost, not which stellar or binary mechanism removed it. The strong wind model at or above solar metallicity struggles to produce BHs above $\sim8$\msun{} (Section~\ref{sec:metal}) and hence cannot explain BH18, BH14 and BH19.
Doubling the smoothing changes $\ln{\rm BF}$ by \thsensbest{} for the best spectrum and by up to \thsens{} for the
others, because single-star mass functions have sharp edges close to observed BHs; smaller differences 
between prescriptions are not significant.

The engines differ most at 3--5\msun{} (Fig.~\ref{fig:theory}b). The rapid engine leaves no BHs there, the delayed
engine \thfgapdelayed\% and the engine of \citet{fryer2022} \thfgapfryer\%, depending on the winds and the
metallicity mixture. If the upper limit of Section~\ref{sec:lowend} were taken at face value, every delayed-engine
spectrum would exceed it, by factors of \thgapfaclo{}--\thgapfachi, and the low evidence of these spectra in
Table~\ref{tab:theory} is largely due to predicting BHs at 3--5\msun. 
\ifdefined\lnBFdelayedcut With the selection function set to zero below 5\msun{} (Section~\ref{sec:lowend}), the best delayed-engine spectrum has
$\ln{\rm BF} = \lnBFdelayedcut{}$ relative to the power law fitted under the same selection, against
$\lnBFdelayedstated{}$ with the criteria as stated\ifdefined\lnBFfryercut\ifdefined\lnBFrapidcut; for the engine of
\citet{fryer2022} the two values are $\lnBFfryercut{}$ and $\lnBFfryerstated{}$, and for the rapid engine
$\lnBFrapidcut{}$ and $\lnBFrapidstated{}$\fi\fi. Much of the penalty of the delayed and \citet{fryer2022} engines thus comes from masses at which the catalogue was
not designed to be sensitive, and what remains above 5\msun{} is comparable to the changes in $\ln{\rm BF}$ of up to
\thsens{} that the smoothing alone produces. \fi
The ranking of the wind prescriptions under the rapid engine does not involve this range, because those spectra
contain no BHs below 5\msun.
They also refer to masses at BH formation, whereas the \gaia{} sample is biased towards BHs that kept a low-mass companion in a wide orbit after the natal kick (Section~\ref{sec:gapdisc}). We therefore do not use the \gaia{} BHs to discriminate between the engines.

\section{Black-hole mass and metallicity}
\label{sec:metal}
\begingroup
\makeatletter\let\gbh@floatreset\@floatboxreset
\def\@floatboxreset{\gbh@floatreset\small\setlength{\tabcolsep}{2.5pt}}\makeatother
\begin{table}
\centering
\caption{Data-driven mass--metallicity relation (selection-corrected): 99th percentile of $p(m\,|\,[\mathrm{M/H}])$ in M$_\odot$ (median and 90\% interval) at three metallicities, and the scaling slope $g = {\rm d}\log_{10} m / {\rm d}[M/H]$ of the shifting model. $n$: systems within $\pm 0.3$ dex.}
\label{tab:fehrelation}
\begin{tabular}{lcccc}
\hline
[M/H] & $n$ & shift model & cap model & no dependence \\
\hline
$+0$ & 15 & $19^{+9}_{-4}$ & $17^{+16}_{-5}$ & $29^{+17}_{-9}$ \\
$-1$ & 2 & $36^{+14}_{-9}$ & $36^{+38}_{-14}$ & $29^{+17}_{-9}$ \\
$-2$ & 1 & $66^{+32}_{-23}$ & $61^{+62}_{-38}$ & $29^{+17}_{-9}$ \\
\hline
\multicolumn{5}{l}{$g = -0.27^{+0.14}_{-0.08}$ (negative: heavier BHs at lower metallicity)} \\
\hline
\end{tabular}
\end{table}

\endgroup

If the companion formed together with the BH progenitor, in isolated binary evolution, its metallicity traces that of the progenitor. Since
line-driven winds are weaker at low metallicity, metal-poor stars should produce heavier BHs. The connection was
drawn for \gaia{} BH3 when it was discovered \citep{panuzzo2024, elbadry2024bh3}; the DR4 sample allows a first
selection-corrected test on a set of BHs with dynamical masses. A metallicity \metal{} is available for \Nmet{}
systems; \Nmetpoor{} of them lie below $-1$ (\metpoorlist), and these include the two heaviest BHs
(Fig.~\ref{fig:metal}).

The inferred metallicities listed in the catalogue are not homogeneous \citep{gaiadr4bh}. The values for BH3 ($-1.87$) and BH5 ($-1.26$; a $G = 17.1$ star) arise from \gaia's low-resolution spectra. For BH15, \citet{andrae2023} give $-1.29$ from the same type of data and $-1.85$ from \gaia's RVS spectra. High-resolution spectrum yields
${\rm [Fe/H]} = -2.56\pm0.12$ and ${\rm [M/H]} = -2.21\pm0.15$ \citep{panuzzo2024} for BH3, 0.3\,dex below the value
adopted here. We use the catalogue values throughout. With the spectroscopic numbers, BH3 would sit 0.3 dex lower in metallicity at
the same mass. The inferred slope would then be somewhat shallower. The
direction of the trend, however, would not change.

We fit two selection-corrected models in which the mass spectrum depends on metallicity. In the first (shift) model, the whole spectrum is rescaled as $m \propto Z^{g}$ (i.e. $m \propto 10^{\,g\,{\rm [M/H]}}$, with $Z/Z_\odot = 10^{\rm [M/H]}$ and [M/H] as listed in the catalogue), mirroring the metallicity dependence of wind mass-loss rates \citep[$\dot M \propto Z^{0.69\text{--}0.85}$;][]{vink2001}. In
the second (cap) model, only the maximum mass depends on metallicity, as expected if winds matter primarily for the
most massive progenitors. The
systems without a measurement (\nomet) remain in the fit, with \metal{} marginalised over a broad prior,
$\mathcal{N}(-0.3, 0.4)$. The selection function for metal-poor companions is computed separately
(Section~\ref{sec:selection}).

The scaling slope is $g = \gscale{}$. The 99th percentile of the mass distribution is
$\mninetynineshiftzero{}$\msun{} at solar metallicity and $\mninetynineshiftminusone{}$\msun{} at \metal{}$=-1$
(Table~\ref{tab:fehrelation}). Relative to the same model without a dependence, the shift model has
$\ln{\rm BF} = \lnBFshift{}$ ($\lnBFshiftalt{}$ under the alternative priors) and the cap model $\lnBFcap{}$. A dependence on metallicity, in the expected direction, is therefore preferred. The preference is modest and rests on few systems: it becomes $\lnBFshiftnoBHthree{}$ without BH3, $\lnBFshiftnoBHfifteen{}$ without BH15 and $\lnBFshiftnoheavy{}$ without both. This is unavoidable for a relation defined by its metal-poor end. The two systems are nevertheless informative. The power law fitted to all \Nbh{} BHs predicts \predthirtyfive{} (\predlothirtyfive--\predhithirtyfive) BHs at \wthirtyfive\msun{} (Section~\ref{sec:heavy}), and a random draw of \Nmet{} stars at these distances would contain \Nmpexp{} with [M/H]~$< -1$ on average (Section~\ref{sec:heaviest}). When so few are expected, finding two heavy BHs, both with metal-poor companions, is unlikely to be a coincidence. We do not attach a probability to it, because the threshold and the systems were chosen after inspecting the sample.


Fig.~\ref{fig:metal}c compares the data with the largest BH that a single star of each metallicity can form,
for each wind prescription with the delayed engine of \citet{fryer2012}, and from the
fitting formulae of \citet{spera2015}. For each BH we compute the probability that it lies below that maximum
(Appendix~\ref{app:feas}). BHs that exceed it at the 95\% level are found for two prescriptions.
With the winds of \citet{hurley2000} these are BH3 and BH15. With those of \citet{vink2001} they are BH18, a
17\msun{} BH whose companion has solar metallicity, and BH14 and BH19, whose companions are metal-rich
(\metal{}$\,\simeq +0.3$). The second case qualifies the result of Section~\ref{sec:theory}, where the same winds reproduced the bulk of the masses. With the \textsc{cosmic} defaults they leave no BH heavier than 8\msun{} at solar metallicity, about half the maximum of \citet{belczynski2010} with the same hot-star rates. The difference comes from the treatment of luminous blue variables and helium stars \citep[for the spread among wind models at solar metallicity, see][]{romagnolo2026b}.
None of the prescriptions in our model accounts for both the low typical
mass of the \gaia{} BHs and the most massive BHs with companions of solar or higher metallicity.

These comparisons rest on assumptions of non-interaction of the progenitors of the binaries. The present metallicity of the companion is
taken as that of the progenitor, which a captured companion or surface pollution would violate. \metal{} is used
as given, whereas winds respond mainly to iron, which in $\alpha$-enhanced metal-poor stars lies 0.2--0.3\,dex
below \metal{} \citep{salaris1993}. The theoretical curves are for single stars.

\section{Discussion}
\label{sec:disc}
\subsection{The difference from the GW primary masses}
\label{sec:whylower}
The \gaia{} BHs are concentrated near 8\msun, whereas the first peak of the GW primary masses lies near 10\msun. 
The GW primary-mass distribution also predicts fewer BHs below \gwlowedge\msun{} than \gaia{} finds. Neither comparison
is conclusive on its own (Sections~\ref{sec:features} and \ref{sec:gwshape}), but the two have the same sign. Several
effects can produce a difference of this sign, and \Nbh{} systems do not allow us to separate them.

By definition, the GW peak is a feature of the primary mass, the heavier BH of each merging pair,
whereas every \gaia{} system contributes its only BH. \ifgwsecdone\else If two BHs are drawn from a Gaussian peak of width $\sigma$ and paired at random, the heavier one lies
$\sigma/\sqrt{\pi} \simeq 0.56\,\sigma$ above the mean of the peak on average, and less if equal masses are preferred. \fi
The quantitative effect of this in the GW population depends on the mass ratios of the binaries in the peak, which are still debated. In GWTC-4.0 the peak lies at $\gwmuprim{}$\msun{} in
primary mass, the mass-ratio distribution of the binaries in it peaks at $q = \gwqpeak{}$, the secondary masses
are most frequent at 7.5--9\msun, and a single mass function for both components, combined with a pairing
function, peaks at $\gwmucomp{}$\msun{} \citep{lvk2025gwtc4pop}.  
Against such a component-mass peak the \gaia{} concentration shows no offset beyond its uncertainty. GWTC-5.0,
however, finds less support for unequal masses in the 10\msun{} peak, which it detects in the secondary as well as
in the primary masses, and an overall preference for equal masses \citep{lvk2026gwtc5pop}. 
\ifgwsecdone
Section~\ref{sec:gwshape} suggests that this effect is substantial: with the secondary masses of the GWTC-5.0 model, or
with both components, in place of the primary masses, the shortfall below \gwlowedge\msun{} disappears. Its size is not settled, since both distributions depend on the
pairing where the GW results are least certain.
\else
The strength of this preference remains uncertain, and could be tested by comparing secondary mass distribution of the merging BHs as the \gaia{} mass spectrum, as Section~\ref{sec:gwshape} does for the primary masses.
\fi

Uncertainty in the formation environment of the systems also contributes. In isolated-binary models the $\sim$9\msun{} peak of
merging BHs arises from stable mass transfer, and the first supernova removes the systems with the lightest BHs
from the merging population \citep{vanson2022}. This filter does not apply to BHs with low-mass companions in
wide orbits. For the dormant BHs themselves, population models give predictions that depend strongly on their initial
assumptions. In the isolated-binary models of \citet{mapelli2026}, the mass function of dormant BHs peaks at
8--10\msun{} for the rapid supernova engine with natal kicks like those of Galactic neutron stars; the delayed and
compactness-based engines produce many BHs of 3--8\msun, and kicks reduced by fallback leave a large population of
16--32\msun{} BHs, irrespective of the engine. The isolated and star cluster models that \citet{marinpina2026dr4} compare with
the DR4 catalogue both predict larger BH masses than are observed. A concentration near 8\msun{} with few BHs
above 20\msun{} is thus not a generic outcome of the models. Within those of \citet{mapelli2026} it favours large
natal kicks, as do the orbital eccentricities according to the same authors.  
Kicks that decrease with BH mass act in the opposite sense at the lowest masses, where they unbind wide binaries with light BHs more easily than the tighter progenitors of GW sources \citep{fishbach2025}. Moreover, a \gaia{} BH is a single draw from the IMF with a low-mass companion only if the binary formed in that configuration. Of the detected DR4 systems, $\sim43\pm16$\% have been attributed to assembly in star clusters \citep{marinpina2026dr4}, where exchange encounters
favour the most massive BHs \citep{hillsfullerton1980}.

The third effect is metallicity. The companions of \gaia{} BHs have a median \metal{} of $\fehmed{}$, while population-synthesis models predict that merging BHs come predominantly from metal-poor progenitors, whose merger efficiency is much higher \citep{mapelli2017, giacobbo2018}. Stronger winds at higher metallicity lower BH masses, but stellar models
suggest that the effect is concentrated at high masses. The remnant masses of stars below $\sim$30\msun{} depend only weakly on metallicity
\citep{spera2015, spera2017}, 
the characteristic BH masses of stripped stars, about 9 and 16\msun, hardly change over a wide range of
metallicities \citep{schneider2023}, and the locations of the features in the mass distribution of merging BHs are
robust to the assumed metallicity-dependent star formation history \citep{vanson2023}. A near-solar population
should hence differ from the GW one mainly by a steeper decline above the peak and by the absence of a heavy tail,
and less by the position of the peak itself. The \gaia{} sample fits this picture, with a steep slope, few BHs above 20\msun, and the two exceptions orbited by
metal-poor stars (Section~\ref{sec:heaviest}). A shift of the peak with metallicity cannot be measured from
\Nbh{} systems.

The slope of the mass function does not by itself measure the IMF. If the BH mass
scaled as $M_{\rm BH} \propto M_{\rm ZAMS}^{\beta}$ and no other parameter is assumed to be mass-dependent, an IMF
${\rm d}N/{\rm d}M_{\rm ZAMS} \propto M_{\rm ZAMS}^{-a}$ gives $\alpha = 1 + (a-1)/\beta$; for $a = 2.3$
\citep{kroupa2001} the measured slope corresponds to $\beta = \betaimf{}$ (\betaimflo--\betaimfhi). Such slow growth of BH mass with initial mass is expected if winds or stripping remove an increasing share of the more massive progenitors, but binary survival post natal-kick is also mass dependent, and the two effects cannot be separated with these data. The initial mass ratios cannot be tested either: the luminous companions, of 0.4--2.2\msun, are
those that the catalogue criteria allow, and three of them are remnants of more massive stars.

\subsection{The heaviest black holes and the role of metallicity}
\label{sec:heaviest}
BHs as massive as \heavylist{} are expected to be rare in a Galactic sample. \gaia{} finds a BH only through a luminous low-mass companion. Such stars are mostly disc stars of
near-solar metallicity, and if the BH progenitor formed with its companion, it shared that metallicity. At that metallicity winds limit BH masses
\citep{belczynski2010}. Stars with \metal{}$< -1$ belong mostly to the stellar halo, which in our Galaxy model holds
\mpsharelocal\% of the stars near the Sun \citep{juric2008} and \mpshare\% of those at the distances of our systems.

Yet \Nmp{} of the \Nmet{} companions with a measured metallicity have \metal{}$< -1$ (\mplist), and they include
both BHs at \wthirtyfive\msun. A random draw of \Nmet{} stars at these distances would contain \Nmpexp{} such stars
on average. Observed fractions are similar or lower--- $\sim$0.5\% of the \gaia{} astrometric binaries at the distances of
the neutron-star candidates of \citet{elbadry2024ns} are on halo orbits, and about one star in $10^4$ near the Sun
is as metal-poor as the companion of \gaia{} BH3 \citep{elbadry2024bh3}. These numbers describe stars in general.
They do not predict how many BH binaries should be metal-poor, because whether a BH keeps a wide, low-mass companion
depends on its natal kick, on the mass lost at collapse and on earlier interaction. All three vary with metallicity,
and we model none of them. We also chose the threshold of $-1$ after inspecting the sample.

The present data do not provide sufficient evidence to discriminate amongst the possible explanations. Wide BH companions, and massive ones especially,
may be more common around metal-poor stars than around disc stars. Metal-poor clusters may assemble such binaries
dynamically, as proposed for \gaia{} BH3 in the ED-2 stream \citep{marinpina2024, marinpina2026}; isolated evolution
remains possible \citep{iorio2024}. Cluster models predicted that about a fifth of the dormant BHs formed in clusters and detected in DR4 would exceed 30\msun{} \citep{marinpina2026b}. Given the share of the DR4 systems attributed to clusters (Section~\ref{sec:whylower}), the two BHs above 30\msun{} among the \Nbh{} are consistent with this prediction. The follow-up behind the published list may have favoured such systems.
BHs this massive are also expected to form with little mass loss and small natal kicks, which helps a wide companion
to stay bound. Two systems cannot show whether they mark a pile-up like the $\sim$35\msun{} feature of the GW
spectrum or the smooth tail of the BHs left by metal-poor stars. The metallicity analysis of
Section~\ref{sec:metal} suggests that a tail is sufficient.

The same \heavylist{} systems control the comparison with the GW spectrum above 20\msun. Part of the GW heavy tail may be
built by repeated mergers in dense clusters \citep{antonini2025, chattopadhyay2023, antonini2026}, which have no
counterpart among BHs with stellar companions, and the rest comes from metal-poor star formation that contributes
little to the Galactic disc. That the GW distribution predicts \gwpredtwenty{} BHs above 20\msun{} where \gaia{}
finds \obstwenty{} has the sign expected from both, although the difference is not significant.

\subsection{The lower mass gap}
\label{sec:gapdisc}
No BH of the DR4 catalogue lies at 3--5\msun. For the reasons given in Section~\ref{sec:lowend} we do not interpret
this as a measurement of the gap, and light BHs with luminous companions are known from other searches: G3425 hosts
a candidate of $\sim$3.6\msun{} \citep{wang2024}, the compilation of \citet{nambena2026} contains several, and
merging binaries contain objects in the gap \citep{lvk2024gw230529}. Even a complete catalogue of dormant BHs with
low-mass companions would not sample BHs at birth. In kick prescriptions modulated by fallback
\citep{fryer2012, giacobbo2020} the lightest BHs receive the largest natal kicks, approaching those of neutron
stars, while the orbital velocities of the \gaia{} binaries are a few tens of km\,s$^{-1}$, and exchange encounters
in clusters favour the most massive BHs \citep[e.g.][]{hillsfullerton1980, chattopadhyay2022, marinpina2024three}.
A dearth of light
BHs in wide binaries would therefore constrain formation and retention together, as \citet{fishbach2025} discuss for the DR3 sample. A search of the DR4 orbits designed for companions of
3--5\msun, with a matching selection function, would determine their frequency.


\subsection{Caveats}
\label{sec:caveats}
The main limitation of this work lies on the selection function for \gaia{}. It covers the scanning law, the astrometric cascade and
the published cuts, but not the reliability vetting that turned candidates into the catalogue, nor the spectroscopic
follow-up. If these steps favoured heavy BHs, which have larger orbits and velocity amplitudes, some selection
remains in the data. The thresholds of the DR4 orbit pipeline are partly assumed (Section~\ref{sec:selection});
halving the threshold on $a_0/\sigma_{a_0}$ changes the median period (Section~\ref{sec:pe}) but none of the mass-spectrum results. The selection
model also fails two predictive checks: it places the systems farther away than observed and gives them giant
companions more often (Appendix~\ref{app:robust}). The vetting can remove luminous candidates preferentially, as the catalogue paper reports for its
uncertain candidates \citep{gaiadr4bh}. This unmodelled step depends on the companion and
possibly on the mass of the BH. 
None of the variations that we tried moves a mass result by more than a quarter of its
uncertainty, but we cannot exclude a residual dependence on mass.

We use the BH masses as published; they depend on the masses adopted for the companions. The metallicities come from
heterogeneous sources (Section~\ref{sec:metal}). The single-star mass functions ignore binary interaction and
assume that the companion still has the metallicity of the progenitor. The LVK models describe the primary masses of
merging binaries, a different population from the \gaia{} BHs, and are uncertain below $\sim$8\msun{}
(Section~\ref{sec:lowend}). Orbits longer than $\sim$5000\,d are outside the catalogue, as are acceleration
solutions, and the population at longer periods is unconstrained.

\section{Conclusions}
\label{sec:conc}
We have inferred the BH mass distribution of the dormant BHs of \gaia{} DR4, fitting the distributions of orbital period and eccentricity jointly and correcting for the selection of the published catalogue. The results apply to BHs with
low-mass companions in orbits of 1--5000\,d and rest on \Nbh{} systems. Our main findings are as follows.
\begin{itemize}
\item The BH masses are concentrated at 7--10\msun. The median is $\mmed{}$\msun, 95\% of the BHs are lighter than
$\mninetyfive{}$\msun, and above $\simeq$\edgeround\msun{} the mass function falls as a power law of slope
$\plalpha{}$. Non-parametric and parametric descriptions agree, and the correction for selection is small in mass.
\item The data do not require a peak in addition to a steep power law, nor do they exclude one. Described as a
peak, the concentration lies near 8\msun, close to the masses of BHs in X-ray binaries and below the first peak
of the GW primary masses. The offset between the two peaks\ifdefined\ppeaktenlower{} (the \gaia{} one is the lower
with a probability of $\ppeaktenlower$)\fi{} is indicative only, since their locations are
parameters of different models.
\item Used as the \gaia{} mass spectrum, the GWTC-5.0 primary-mass distribution is not disfavoured by the Bayesian
evidence. Nevertheless, it predicts fewer BHs below \gwlowedge\msun{} than are observed (\gwpredlow{} against
\obslow), even for curves that best match the \gaia{} masses, and without BH3 and BH15 its tail is disfavoured.
\ifgwerrdone
With measurement errors included, as many as observed occur in a fraction $\pgwerrlow$ of simulated catalogues.
\ifgwsecdone The secondary masses and both components together, derived from the same GW model, show no such
deficit (fractions of $\pgwseclow$ and $\pgwcomplow$). \fi
The GW distributions are themselves uncertain at these masses. The difference may arise from the definition of the primary mass, from the formation channel or from metallicity;
this sample is unable to separate.
\else
We attach no significance to the deficit, because measurement errors are not included in the prediction and the GW
distribution is uncertain at these masses.
\fi
\item Two BHs, BH3 and BH15, lie at 30--40\msun, more than a single power law fitted to the sample predicts. The
excess disappears if either is removed. Both have metal-poor companions, as does one further system, and such metal-poor stars are a minority at these distances. A dependence of BH mass on metallicity is preferred over none.
If metallicity sets these masses, the two BHs need not be products of
earlier mergers. Low metallicity favours massive BHs in clusters and in
isolated binaries alike, so a high BH mass does not by itself point to
either channel. Any estimate of the fraction of systems from each channel
that uses the BH mass inherits this ambiguity.
\item Single-star mass functions match the bulk of the \gaia{} masses only with
the strongest wind prescription considered here, i.e., only if the progenitors lose much of
their mass. Stripping in a binary would have the
same effect. The same winds, however, cannot produce the heaviest BHs with
companions of solar or higher metallicity. No single prescription accounts
for both.
\item The catalogue contains no BH below \mobsmin\msun{}. Since it was
constructed to select companions more massive than $\sim$5\msun, this
absence does not constitute a measurement of the lower mass gap. We
therefore refrain from using the formal upper limit on the 3--5\msun{}
population, and from the comparison of supernova engines that it would
permit.
\end{itemize}

\newcommand{\acktext}{We thank Jack Heinzel for discussions on PixelPop. We acknowledge Sylvia Biscoveanu and Sharan Banagiri for comments and discussions. 
This work presents results from the European Space Agency (ESA) space mission \gaia. \gaia{}
data are being processed by the \gaia{} Data Processing and Analysis Consortium (DPAC). Funding for the DPAC is
provided by national institutions, in particular the institutions participating in the \gaia{} MultiLateral
Agreement (MLA). The \gaia{} mission website is \url{https://www.cosmos.esa.int/gaia}. The \gaia{} archive website
is \url{https://archives.esac.esa.int/gaia}. This work has made use of the population data products released by
the LIGO Scientific Collaboration, the Virgo Collaboration and the KAGRA Collaboration with GWTC-5.0
\citep{lvk2026gwtc5data}. DMP acknowledges support from the Deutsche Forschungsgemeinschaft (DFG, German Research Foundation) through project number 546850815 (acronym: DoBlack) and under Germany's Excellence Strategy EXC 2181/1 - 390900948 (the Heidelberg STRUCTURES Excellence Cluster).}
\newcommand{\datatext}{The \gaia{} DR4 catalogue of dormant BHs \citep{gaiadr4bh} and the GWTC-5.0 population data
release \citep{lvk2026gwtc5data} are public. The selection-function tables, the posterior samples and the analysis
code of this work will be made available on publication.}

\newcommand{\aitext}{Analysis code and plotting routines were written partly with the aid of Claude (Opus 4.8, Anthropic). }
\ifapj
\begin{acknowledgments}
\acktext
\end{acknowledgments}
\facilities{Gaia}
\software{\textsc{gaiamock} \citep{gaiamock}, \textsc{NumPyro} \citep{phan2019}, \textsc{dynesty} \citep{speagle2020},
\textsc{cosmic} \citep{breivik2020}}
\section*{Data availability}
\datatext
\section*{Use of AI tools}
\aitext
\fi

\bibliographystyle{\mybibstyle}
\bibliography{refs}

\clearpage
\appendix

\makeatletter
\renewcommand{\fps@table}{!htbp}\renewcommand{\fps@figure}{!htbp}
\renewcommand{\topfraction}{0.9}\renewcommand{\bottomfraction}{0.9}\renewcommand{\textfraction}{0.05}
\renewcommand{\floatpagefraction}{0.7}
\renewcommand{\dbltopfraction}{0.9}\setcounter{dbltopnumber}{3}\renewcommand{\dblfloatpagefraction}{0.7}
\setlength{\@fptop}{0pt}\setlength{\@fpsep}{10pt plus 6pt minus 4pt}\setlength{\@fpbot}{0pt plus 1fil}
\setlength{\@dblfptop}{0pt}\setlength{\@dblfpsep}{10pt plus 6pt minus 4pt}\setlength{\@dblfpbot}{0pt plus 1fil}
\makeatother
\section{The sample}
\label{app:sample}
Table~\ref{tab:sample} lists the systems and the measurements used in the inference. This is directly extracted from Table~1 in \cite{gaiadr4bh}, and reproduced here for convenience.
\begin{table*}
\centering
\caption{The sample of \Nbh{} dormant BHs. Solution type, as in the DR4 catalogue:
O = astrometric orbit (Orbital), A = astrometric and spectroscopic data
fitted together (AstroSpectroSB1), S = spectroscopic orbit only (SB1),
OS = separate astrometric and spectroscopic solutions. BH masses are used
as listed.}
\label{tab:sample}
\begin{tabular}{llcccccc}
\hline
Name & \textit{Gaia} DR4 source\_id & Type & $G$ & $P_\mathrm{orb}$ [d] & $e$ & $M_\star$ [M$_\odot$] & $M_{\rm BH}$ [M$_\odot$] \\
\hline
BH1 & 4373465352415301632 & O & 13.79 & 185.425 & 0.432 & $0.93\pm0.08$ & $8.69\pm0.20$ \\
BH2 & 5870569352746779008 & OS & 12.30 & 1276.85 & 0.517 & $0.97\pm0.06$ & $8.89\pm0.15$ \\
BH3 & 4318465066420528000 & A & 11.25 & 4399.63 & 0.739 & $0.81\pm0.05$ & $31.11^{+0.62}_{-0.60}$ \\
BH4 & 6081751760764752640 & S & 13.43 & 1.8778 & 0.031 & $1.12\pm0.03$ & $8.89^{+0.71}_{-0.28}$ \\
BH5 & 269409795101728128 & O & 17.08 & 1174 & 0.79 & $0.71\pm0.01$ & $12.84^{+7.58}_{-4.80}$ \\
BH6 & 482419939396318208 & O & 14.81 & 2951 & 0.49 & $0.45\pm0.10$ & $9.80^{+1.67}_{-1.57}$ \\
BH7 & 1107730481491145216 & O & 15.36 & 1821 & 0.19 & $1.11\pm0.09$ & $14.30^{+1.92}_{-1.57}$ \\
BH8 & 1857856724589659776 & O & 14.26 & 1828 & 0.48 & $1.31\pm0.08$ & $11.01^{+0.64}_{-0.61}$ \\
BH9 & 1967933059893033472 & O & 16.77 & 1333.3 & 0.64 & $0.92\pm0.07$ & $10.23^{+3.39}_{-2.32}$ \\
BH10 & 2047645660063606144 & O & 16.44 & 1820 & 0.15 & $0.45\pm0.10$ & $8.88^{+1.97}_{-1.50}$ \\
BH11 & 2078568806098099840 & O & 15.71 & 164.13 & 0.66 & $0.94\pm0.03$ & $7.87^{+1.05}_{-0.92}$ \\
BH12 & 2898663433685425024 & A & 12.12 & 1790.3 & 0.426 & $1.15\pm0.09$ & $9.40^{+0.42}_{-0.41}$ \\
BH13 & 3454703849879783936 & O & 16.32 & 1147 & 0.19 & $1.42\pm0.09$ & $6.03^{+1.54}_{-1.10}$ \\
BH14 & 4103755493819511168 & O & 14.29 & 1237 & 0.21 & $2.03\pm0.09$ & $9.74^{+0.83}_{-0.73}$ \\
BH15 & 4144158418573343744 & A & 12.87 & 2620.7 & 0.49 & $0.80\pm0.10$ & $37.40\pm1.70$ \\
BH16 & 4235627310590648832 & O & 14.34 & 925.48 & 0.9 & $0.91\pm0.05$ & $7.59^{+0.98}_{-0.88}$ \\
BH17 & 4306674419080509312 & O & 12.57 & 21.6491 & 0.002 & $2.18\pm0.11$ & $7.82^{+1.47}_{-1.29}$ \\
BH18 & 4631221011454900864 & O & 14.55 & 1902 & 0.06 & $1.01\pm0.08$ & $17.23^{+0.71}_{-0.68}$ \\
BH19 & 4649839827835173120 & O & 16.19 & 621.99 & 0.04 & $0.86\pm0.04$ & $7.05^{+0.76}_{-0.66}$ \\
BH20 & 4794771545020267136 & O & 16.37 & 585.95 & 0.43 & $0.71\pm0.01$ & $7.82^{+0.81}_{-0.71}$ \\
BH21 & 4967649197068254080 & O & 18.30 & 172.78 & 0.03 & $0.37\pm0.03$ & $10.24^{+0.79}_{-0.73}$ \\
BH22 & 5318768172295153664 & O & 14.67 & 104.2 & 0.71 & $0.93\pm0.06$ & $12.14^{+2.00}_{-1.78}$ \\
BH23 & 5370984769776187008 & O & 16.74 & 2144 & 0.85 & $0.83\pm0.03$ & $7.49^{+2.10}_{-1.78}$ \\
BH24 & 5599968713481553664 & O & 16.01 & 2117 & 0.76 & $0.86\pm0.07$ & $9.16^{+1.35}_{-1.13}$ \\
BH25 & 5842914917272391424 & O & 15.58 & 1397 & 0.32 & $0.92\pm0.21$ & $7.37^{+0.67}_{-0.61}$ \\
BH26 & 6905816175086865792 & A & 13.36 & 1984.4 & 0.34 & $0.83\pm0.02$ & $8.13^{+0.87}_{-0.79}$ \\
\hline
\end{tabular}
\end{table*}

\section{Validation and robustness}
\label{app:robust}
\begin{figure*}
\centering
\includegraphics[width=\textwidth]{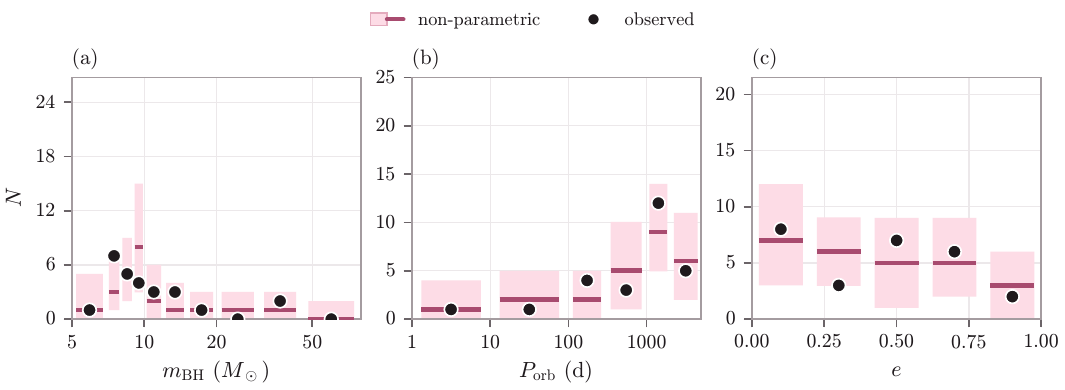}
\caption{Posterior predictive check. Boxes: 90\% range of the number of systems per bin in catalogues of the observed
size drawn from the inferred population through the selection function (dark line: median); dots: observed numbers.}
\label{fig:ppc}
\end{figure*}

Fig.~\ref{fig:ppc} compares the observed numbers of systems per bin with
catalogues drawn from the inferred population through the selection
function. All bins fall inside the 90\% predicted
range, and the predictive $p$-values for the heaviest BH, the lightest BH,
the median period and the median eccentricity are \ppcmax, \ppcmin, \ppcP{}
and \ppce, respectively.
\begin{table*}
\centering
\caption{Evidence of the BH mass models, all fitted to the same data with the same orbital models. $\ln{\rm BF}$ is relative to the best fitted model, under the main and the alternative priors. Fitted models: nested sampling (error shown). Fixed spectrum: exact quadrature over the orbital parameters; its error is the uncertainty of the mean over the GW posterior curves. The 16 single-star spectra are in Table~\ref{tab:theory}. Bayes factors are supporting evidence only: they depend on the prior ranges, and without a mock catalogue their false-alarm rate at this sample size is not calibrated.}
\label{tab:models}
\begin{tabular}{lccc}
\hline
Model & $\ln Z$ & $\ln$ BF & $\ln$ BF (alt.) \\
\hline
power law & $-48.28 \pm 0.12$ & $0.0$ & $-2.5$ \\
power law + peak & $-48.78 \pm 0.14$ & $-0.5$ & $-1.0$ \\
power law, log-normal $P$ & $-49.73 \pm 0.12$ & $-1.4$ & $-4.3$ \\
LVK default (broken power law + 2 peaks), LVK priors & $-49.49 \pm 0.15$ & $-1.2$ & $-0.7$ \\
LVK GWTC-3 (power law + peak), GWTC-3 priors & $-48.30 \pm 0.14$ & $0.0$ & $0.0$ \\
GWTC-5.0 primary-mass distribution, not fitted & $-45.95 \pm 0.03$ & $+2.3$ & $+0.6$ \\
\hline
\end{tabular}
\end{table*}

\begin{figure*}
\centering
\includegraphics[width=0.9\textwidth]{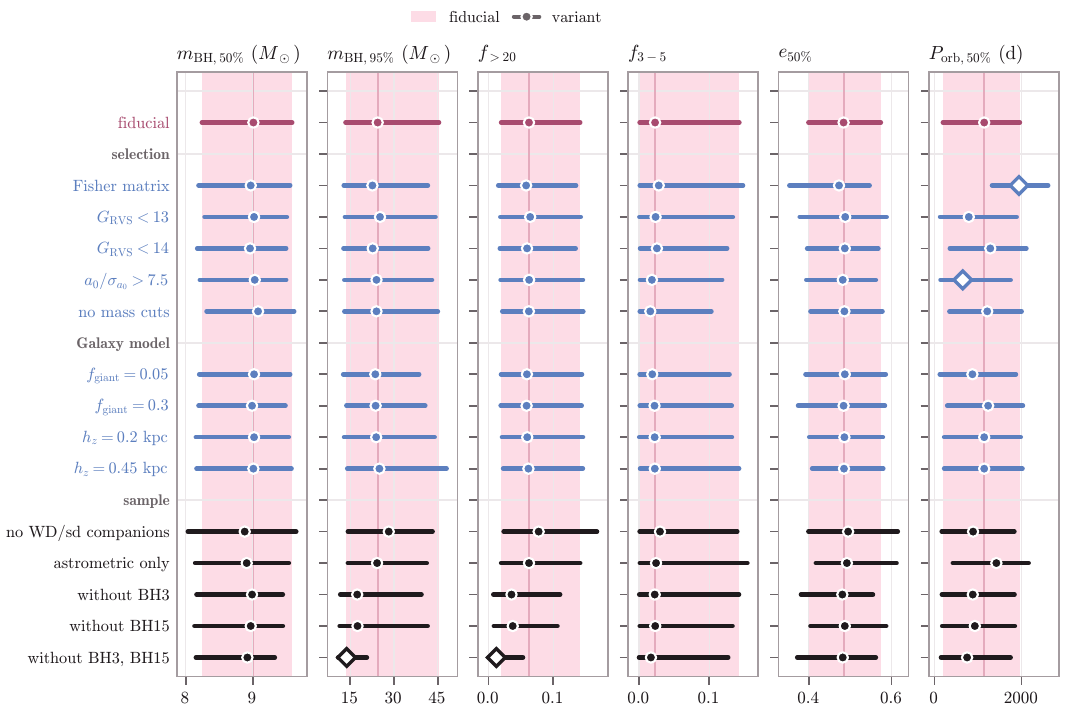}
\caption{Robustness of the non-parametric results. In each panel the top row and shaded strip give the fiducial fit (median and 90\% interval); every other row changes the selection function or Galaxy model (blue) or the sample (black). Panels show the median and 95th percentile of $m_{\rm BH}$, the fractions above 20\msun{} ($f_{>20}$) and at 3--5\msun{} ($f_{3-5}$), and the median $e$ and $P_{\rm orb}$. Open diamonds mark medians that shift by more than a quarter of the fiducial interval.}
\label{fig:robust}
\end{figure*}

Fig.~\ref{fig:robust} shows how the main results respond when one ingredient of the analysis is changed. We vary
the way in which detectability is computed (the Fisher-matrix estimate in place of \textsc{gaiamock}; no selection), the Galaxy model behind it (the fraction of giant companions, the scale height of the disc, the slope of the
IMF of the companions), the thresholds of the selection (the magnitude limit of the spectroscopic channel, the
significance $a_0/\sigma_{a_0}$, the catalogue's mass cuts) and the sample (without BH3, without BH15, without both,
without the three systems with a white dwarf or subdwarf companion, astrometric orbits only). None of the changes
to the
selection function moves a mass result by more than a quarter of its 90\% interval. The median mass with the
Fisher-matrix selection is $\mmedfisher{}$\msun, against $\mmed{}$\msun. The median period is more sensitive: it
becomes $\Pmedfisher{}$\,d with the Fisher-matrix selection and $\Pmedalow{}$\,d for $a_0/\sigma_{a_0} > 7.5$, for
which the upper limit at 3--5\msun{} is \fgapULalow{} instead of \fgapUL. Changes of the sample matter only for the
tail: without BH3 and BH15 the 95th-percentile mass and the fraction above 20\msun{} decrease. To test the assumption that mass, period and eccentricity are independent,
we refit the \Nbh{} systems on a $20\times12\times8$ grid in $\ln m$,
$\ln P$ and $e$, with neighbouring pixels coupled by the conditional
autoregressive prior of PixelPop \citep{heinzel2025}, and allow a
two-dimensional field for each pair of parameters. The mass
distribution remains unchanged, and no pair shows a correlation broadly, though with
\Nbh{} systems only a strong one would be detectable.

The Fisher-matrix estimate replaces the simulated fits of \textsc{gaiamock} by their expected precision. For 10\,000 draws from the Galaxy model we generate synthetic epochs over 2009\,d (on average 77 field-of-view transits, a number that varies with ecliptic latitude as in the scanning law, at random times and scan angles) with the per-transit uncertainty of \textsc{gaiamock}. For each period and eccentricity, the Fisher matrix of the twelve-parameter along-scan model (five astrometric parameters, four Thiele--Innes constants, $\ln P$, $e$ and the orbital phase) gives the expected uncertainties of $a_0$, $\varpi$ and $f_m$. Each selection criterion is met with probability $\Phi(\Delta)$, where $\Delta$ is the distance of the expected value from the threshold in units of its uncertainty. The detection probability is the product of these, of the probability that the single-star solution has a renormalised unit weight error above 1.4, which triggers the orbital fit, and of the cut in $G$; the spectroscopic channel is added as for \textsc{gaiamock}.

Evaluated at the hyperparameter samples of the LVK release, our implementation of the default LVK model reproduces the released GWTC-5.0 primary-mass curves to a total-variation distance of at most \bptvhi.

The selection model fails two predictive checks, both concerning the
luminous companions. It places the detected systems at a median distance of
\distpred{} (\distpredlo--\distpredhi)\,kpc, where \distobs\,kpc is
observed, and predicts that \giantpredpct{}
(\giantpredlopct--\giantpredhipct)\% of the companions are giants
($M_G < 2.5$), where \Ngiantobs{} of \Nbh{} are. Among the variants of the
Galaxy model only the one with the lowest giant fraction approaches the
observed fraction of giants, and none reproduces the distances. Either the
Galaxy model contains too many distant giants, or the vetting of the
catalogue, which we do not model, removed luminous candidates
preferentially: most of the uncertain candidates are brighter than
$M_{G,0} = 0$ \citep{gaiadr4bh}. Both would change the absolute detection
probability and, through the coupling between mass and distance, could
change its dependence on mass. The refits with the variant Galaxy models
indicate that the first effect is small (Fig.~\ref{fig:robust}). We cannot
test the second, and it remains the largest systematic uncertainty we can
identify.

\section{Model evidence}
\label{app:evidence}
Table~\ref{tab:models} compares the evidence of the mass models, and Table~\ref{tab:theory} that of the single-star
mass functions.
\begin{table*}
\centering
\caption{Single-star BH mass functions (\textsc{cosmic}) used as fixed mass spectra
for the \gaia{} BHs. $f_{3-5}$: predicted fraction of BHs at 3--5\msun{}
(default metallicity mixture; range over the mixtures in brackets).
$\ln{\rm BF}$: evidence relative to the best-fitting model (exact
quadrature; range over the versions of the spectrum in brackets:
equal-weight mixture, twice the smoothing). `excl.': the spectrum gives no
support to the observed BH named in brackets, so its evidence is set by the
density floor and is not quoted.}
\label{tab:theory}
\small
\begin{tabular}{llcccc}
\hline
winds & engine & $f_{3-5}$ & median [M$_\odot$] & max [M$_\odot$] & $\ln{\rm BF}$ \\
\hline
Hurley+00 & rapid & 0.00 [0.00, 0.00] & 8.6 & 28 & excl.\ (BH15) \\
Hurley+00 & Fryer+22 & 0.10 [0.10, 0.10] & 11.5 & 28 & excl.\ (BH15) \\
Hurley+00 & delayed & 0.29 [0.28, 0.35] & 7.3 & 28 & excl.\ (BH15) \\
Vink+01 & rapid & 0.00 [0.00, 0.00] & 7.8 & 44 & $-1.3$ [$-1.3$, $-0.1$] \\
Vink+01 & Fryer+22 & 0.39 [0.32, 0.39] & 6.7 & 44 & $-12.6$ [$-12.6$, $-10.5$] \\
Vink+01 & delayed & 0.56 [0.46, 0.58] & 4.6 & 44 & $-15.6$ [$-15.6$, $-12.3$] \\
Vink+01 $\times 1/3$ & rapid & 0.00 [0.00, 0.00] & 12.3 & 44 & $-7.3$ [$-7.4$, $-7.2$] \\
Vink+01 $\times 1/3$ & Fryer+22 & 0.10 [0.10, 0.13] & 13.0 & 44 & $-21.7$ [$-21.9$, $-19.2$] \\
Vink+01 $\times 1/3$ & delayed & 0.20 [0.20, 0.20] & 8.8 & 44 & $-7.3$ [$-7.4$, $-7.1$] \\
Bj\"orklund+23 & rapid & 0.00 [0.00, 0.00] & 13.9 & 44 & $-12.2$ [$-12.3$, $-11.5$] \\
Bj\"orklund+23 & Fryer+22 & 0.10 [0.10, 0.13] & 13.5 & 44 & $-20.6$ [$-20.8$, $-18.2$] \\
Bj\"orklund+23 & delayed & 0.19 [0.19, 0.19] & 10.4 & 44 & $-11.7$ [$-11.7$, $-11.2$] \\
Krti\v{c}ka+24 & rapid & 0.00 [0.00, 0.00] & 13.9 & 44 & $-12.2$ [$-12.3$, $-11.4$] \\
Krti\v{c}ka+24 & Fryer+22 & 0.10 [0.10, 0.14] & 13.5 & 44 & $-20.3$ [$-20.5$, $-18.0$] \\
Krti\v{c}ka+24 & delayed & 0.19 [0.19, 0.19] & 10.4 & 44 & $-11.6$ [$-11.6$, $-11.1$] \\
Spera+15 (fits) & delayed & 0.19 [0.17, 0.19] & 13.1 & 129 & $-18.6$ [$-18.6$, $-18.1$] \\
\hline
\end{tabular}
\end{table*}

\section{Single-star maximum masses}
\label{app:feas}
\begin{figure*}
\centering
\includegraphics[width=0.9\textwidth]{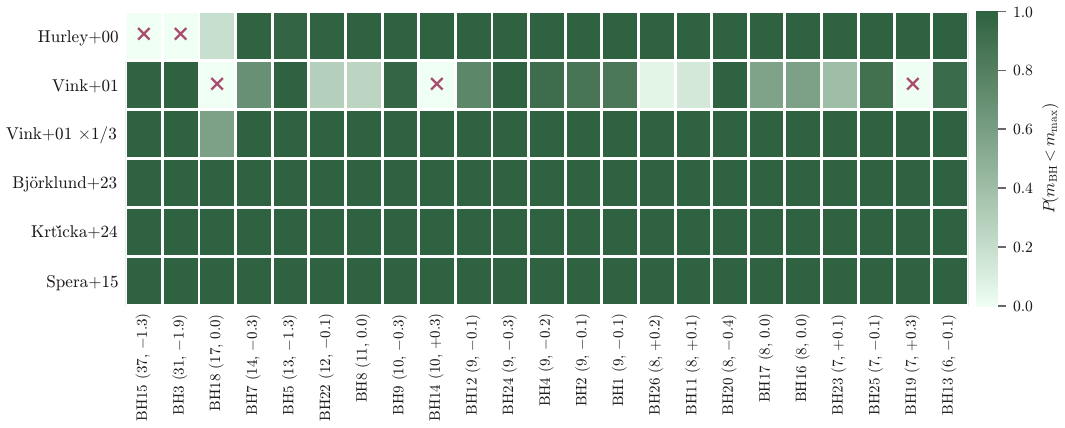}
\caption{Probability that each BH lies below the single-star maximum BH mass at its companion's metallicity, for each
wind prescription. Crosses mark probabilities below 0.05.}
\label{fig:feas}
\end{figure*}

Fig.~\ref{fig:feas} gives, for each BH and each wind prescription, the probability that the BH lies below the
largest BH that a single star of the companion's metallicity can form (Section~\ref{sec:metal});
Table~\ref{tab:fehtheory} lists these maximum masses. The last two columns of the table refer to a variant of the
cap model of Section~\ref{sec:metal} in which the maximum mass follows the metallicity dependence of each
prescription, $m_{\max}({\rm [M/H]}) = \lambda_{\rm th}\, m_{\max}^{\rm th}({\rm [M/H]})$, with a free
normalisation $\lambda_{\rm th}$ (log-uniform prior between 0.3 and 3). The Bayes factors compare the shapes of
this dependence among the prescriptions. Because the cut-off is tapered, $\lambda_{\rm th}$ is a scale and should
not be read as a hard maximum.

\begingroup
\let\gbhcaption\caption
\renewcommand{\caption}[1]{\gbhcaption{#1}\label{tab:fehtheory}}
\begin{table}
\centering
\caption{Single-star maximum BH mass (COSMIC, and the Spera+15 fitting formulae) for each prescription at [M/H] = 0, $-1$, $-2$ (Fryer+12 delayed remnants, $Z_\odot=0.014$), the normalisation $\lambda_{\rm th}$ of the population's upper mass scale when it follows that prescription's [M/H] dependence (median and 90\% interval), and $\ln$ BF of that shape relative to the best prescription.}
\begin{tabular}{lccccc}
\hline
Winds & $m_{\max}^{\rm th}(0)$ & $m_{\max}^{\rm th}(-1)$ & $m_{\max}^{\rm th}(-2)$ & $\lambda_{\rm th}$ & $\ln$ BF \\
\hline
Hurley+00 & 16.5 & 26.2 & 28.3 & 0.923 $[0.348, 2.67]$ & -3.64 \\
Vink+01 winds & 8.0 & 36.9 & 43.8 & 0.666 $[0.434, 1.35]$ & +0.00 \\
Vink+01 $\times 0.33$ & 18.4 & 43.8 & 43.8 & 0.657 $[0.331, 1.99]$ & -2.39 \\
Bj\"orklund+23 & 30.2 & 43.8 & 43.8 & 1.05 $[0.332, 2.64]$ & -3.87 \\
Krti\v{c}ka+24 & 30.0 & 43.8 & 43.8 & 1.12 $[0.329, 2.67]$ & -3.88 \\
Spera+15 fit (no PI) & 34.8 & 84.2 & 127.3 & 0.379 $[0.306, 1.39]$ & -1.91 \\
\hline
\end{tabular}
\end{table}

\endgroup

\section{Priors and prior sensitivity}
\label{app:priors}
Table~\ref{tab:priors1} gives the prior and the posterior of every fitted hyperparameter, under the main priors and
under the alternative priors of the sensitivity test.
\IfFileExists{tables/tab_priors.tex}{
\begin{table*}
\centering
\rotatebox{90}{\begin{minipage}{0.99\textheight}
\caption{Priors and posteriors of the fitted hyperparameters (median and 90\% interval), under the main and alternative priors of the sensitivity test. The flag qualifies the behaviour of the inference: ``data" means that the median moves by less than a quarter of its 90\% interval between the two prior sets; ``sens.", that it moves by more; ``prior" means that the posterior is as wide as the prior; ``UL" and ``LL" mean that these are only an upper or lower limit, respectively. Masses are in M$_\odot$; $\beta$ and $\eta$ are the indices of the period and eccentricity power laws, $s$ the random-walk strengths of the non-parametric model. The flags of the derived numbers are in Table~\ref{tab:results}.}
\label{tab:priors1}
\centering
\scriptsize
\setlength{\tabcolsep}{3.5pt}
\renewcommand{\arraystretch}{0.97}
\begin{tabular}[t]{@{}lllll@{}}
\hline
Parameter & Prior & Posterior & Alt.\ priors & Flag \\
\hline
\multicolumn{5}{@{}l}{\emph{non-parametric}} \\
$s_m$ & half-normal$(2)$ & $3.2^{+1.8}_{-1.3}$ & $4.3^{+4.0}_{-2.1}$ & prior, sens. \\
$s_P$ & half-normal$(2)$ & $1.0^{+1.0}_{-0.5}$ & $0.8^{+1.0}_{-0.5}$ & data \\
$s_e$ & half-normal$(2)$ & $0.6^{+1.6}_{-0.5}$ & $0.3^{+1.3}_{-0.2}$ & data \\
\hline
\multicolumn{5}{@{}l}{\emph{power law}} \\
$\alpha$ & U$(-4,\,8)$ & $4.3^{+1.5}_{-1.1}$ & $4.2^{+1.5}_{-1.1}$ & data \\
$m_{\rm min}$ & U$(3,\,9)$ & $6.1^{+1.3}_{-1.8}$ & $7.0^{+0.8}_{-1.8}$ & sens. \\
$m_{\rm max}$ & U$(15,\,150)$ & $90^{+55}_{-48}$ & $67^{+70}_{-28}$ & prior \\
$\delta_m$ & U$(0.01,\,10)$ & $2.7^{+5.0}_{-2.4}$ & $0.2^{+4.4}_{-0.2}$ & prior, sens., UL \\
$\beta$ & U$(-2,\,2)$ & $0.42^{+0.25}_{-0.21}$ & $0.43^{+0.25}_{-0.22}$ & data \\
$\eta$ & U$(-0.95,\,4)$ & $-0.13^{+0.33}_{-0.24}$ & $-0.12^{+0.32}_{-0.26}$ & data \\
\hline
\multicolumn{5}{@{}l}{\emph{power law + peak}} \\
$\alpha$ & U$(-4,\,8)$ & $5.9^{+1.9}_{-4.2}$ & $6.5^{+4.4}_{-3.1}$ & LL \\
$m_{\rm min}$ & U$(3,\,9)$ & $6.4^{+1.2}_{-2.5}$ & $7.3^{+0.8}_{-1.5}$ & sens. \\
$m_{\rm max}$ & U$(15,\,150)$ & $81^{+62}_{-58}$ & $58^{+79}_{-39}$ & prior \\
$\delta_m$ & U$(0.01,\,10)$ & $2.4^{+5.9}_{-2.2}$ & $0.3^{+4.1}_{-0.3}$ & prior, sens., UL \\
$\beta$ & U$(-2,\,2)$ & $0.43^{+0.26}_{-0.22}$ & $0.43^{+0.25}_{-0.22}$ & data \\
$\eta$ & U$(-0.95,\,4)$ & $-0.13^{+0.31}_{-0.26}$ & $-0.14^{+0.31}_{-0.25}$ & data \\
$\lambda$ & U$(0,\,1)$ & $0.05^{+0.77}_{-0.05}$ & $0.04^{+0.21}_{-0.04}$ & prior, sens., UL \\
$\mu$ & U$(4,\,80)$ & $31^{+11}_{-24}$ & $28^{+13}_{-20}$ & data \\
$\sigma$ & U$(0.5,\,10)$ & $5.8^{+3.8}_{-4.9}$ & $7^{+11}_{-7}$ & prior, sens. \\
\hline
\multicolumn{5}{@{}l}{\emph{log-normal $P_{\rm orb}$}} \\
$\alpha$ & U$(-4,\,8)$ & $4.4^{+1.5}_{-1.2}$ & $4.2^{+1.4}_{-1.1}$ & data \\
$m_{\rm min}$ & U$(3,\,9)$ & $6.0^{+1.3}_{-1.8}$ & $7.0^{+0.8}_{-1.8}$ & sens. \\
$m_{\rm max}$ & U$(15,\,150)$ & $90^{+54}_{-49}$ & $72^{+66}_{-33}$ & prior \\
$\delta_m$ & U$(0.01,\,10)$ & $2.8^{+5.0}_{-2.6}$ & $0.2^{+4.8}_{-0.2}$ & prior, sens., UL \\
$\mu_{\ln P}$ & U$(0,\,9.9)$ & $8.8^{+1.0}_{-1.9}$ & $8.8^{+1.0}_{-2.1}$ & LL \\
$\sigma_{\ln P}$ & U$(0.1,\,5)$ & $3.6^{+1.2}_{-1.1}$ & $3.7^{+3.3}_{-1.2}$ & sens. \\
$\eta$ & U$(-0.95,\,4)$ & $-0.12^{+0.32}_{-0.26}$ & $-0.13^{+0.32}_{-0.25}$ & data \\
\hline
\multicolumn{5}{@{}l}{\emph{LVK default}} \\
$\alpha_1$ & U$(-4,\,12)$ & $6.7^{+4.3}_{-5.9}$ & $8.0^{+3.6}_{-7.1}$ & prior \\
$\alpha_2$ & U$(-4,\,12)$ & $5.7^{+5.8}_{-7.4}$ & $7^{+8}_{-10}$ & prior \\
$m_{\rm break}$ & U$(20,\,50)$ & $37^{+12}_{-15}$ & $31^{+25}_{-14}$ & prior \\
$m_{\rm min}$ & U$(3,\,10)$ & $6.6^{+1.2}_{-2.9}$ & $7.5^{+0.7}_{-1.3}$ & sens. \\
$\delta_m$ & U$(0,\,10)$ & $2.0^{+4.2}_{-1.9}$ & $0.2^{+2.4}_{-0.2}$ & sens., UL \\
$\lambda_0$ & Beta$(1,2)$ on $[0,\,1]$ & $0.71^{+0.25}_{-0.67}$ & $0.86^{+0.11}_{-0.71}$ & prior \\
$\lambda_1/(1-\lambda_0)$ & U$(0,\,1)$ & $0.82^{+0.16}_{-0.46}$ & $0.61^{+0.34}_{-0.52}$ & LL, sens. \\
$\mu_1$ & U$(5,\,20)$ & $8.7^{+8.0}_{-2.1}$ & $11^{+10}_{-3}$ & prior \\
$\sigma_1$ & U$(0.5,\,10)$ & $2.8^{+6.6}_{-2.1}$ & $1.9^{+6.8}_{-1.3}$ & prior, UL \\
$\mu_2$ & U$(25,\,60)$ & $33^{+12}_{-7}$ & $33^{+8}_{-10}$ & data \\
$\sigma_2$ & U$(1,\,10)$ & $7.0^{+2.8}_{-5.0}$ & $5.2^{+8.1}_{-4.4}$ & LL, prior, sens. \\
\hline
\end{tabular}
\hspace{2.5em}
\begin{tabular}[t]{@{}lllll@{}}
\hline
Parameter & Prior & Posterior & Alt.\ priors & Flag \\
\hline
\multicolumn{5}{@{}l}{\emph{LVK default (continued)}} \\
$\beta$ & U$(-2,\,2)$ & $0.45^{+0.25}_{-0.25}$ & $0.44^{+0.25}_{-0.22}$ & data \\
$\eta$ & U$(-0.95,\,4)$ & $-0.11^{+0.36}_{-0.27}$ & $-0.11^{+0.31}_{-0.26}$ & data \\
\hline
\multicolumn{5}{@{}l}{\emph{LVK GWTC-3}} \\
$\alpha$ & U$(-4,\,12)$ & $7.2^{+4.0}_{-2.7}$ & $6.9^{+4.0}_{-2.8}$ & data \\
$m_{\rm min}$ & U$(3,\,10)$ & $6.9^{+1.0}_{-1.5}$ & $7.5^{+0.7}_{-1.6}$ & data \\
$m_{\rm max}$ & U$(30,\,100)$ & $66^{+31}_{-33}$ & $56^{+38}_{-24}$ & prior \\
$\delta_m$ & U$(0,\,10)$ & $1.9^{+4.1}_{-1.7}$ & $0.2^{+4.6}_{-0.1}$ & sens., UL \\
$\lambda$ & U$(0,\,1)$ & $0.040^{+0.100}_{-0.035}$ & $0.041^{+0.096}_{-0.039}$ & UL \\
$\mu$ & U$(20,\,50)$ & $32.3^{+8.0}_{-9.9}$ & $33.0^{+7.6}_{-9.9}$ & data \\
$\sigma$ & U$(1,\,10)$ & $6.7^{+3.0}_{-4.4}$ & $4.8^{+4.5}_{-3.3}$ & prior, sens. \\
$\beta$ & U$(-2,\,2)$ & $0.44^{+0.26}_{-0.22}$ & $0.42^{+0.27}_{-0.21}$ & data \\
$\eta$ & U$(-0.95,\,4)$ & $-0.15^{+0.32}_{-0.25}$ & $-0.11^{+0.31}_{-0.25}$ & data \\
\hline
\multicolumn{5}{@{}l}{\emph{metallicity: shift}} \\
$\alpha$ & U$(-4,\,8)$ & $5.8^{+1.9}_{-1.8}$ & $5.7^{+1.9}_{-1.9}$ & LL \\
$m_{\rm min}$ & U$(3,\,9)$ & $5.7^{+1.5}_{-1.6}$ & $5.6^{+1.5}_{-1.6}$ & data \\
$\delta_m$ & U$(0.01,\,10)$ & $3.4^{+5.6}_{-3.1}$ & $3.6^{+5.3}_{-3.2}$ & prior \\
$\eta_{\rm max}$ & log-U$(2,\,50)$ & $11^{+32}_{-9}$ & $10^{+72}_{-9}$ & prior, sens., UL \\
$m_{\rm max}$ & U$(15,\,150)$ & $83^{+60}_{-59}$ & $46^{+84}_{-29}$ & prior, sens. \\
$\beta$ & U$(-2,\,2)$ & $0.43^{+0.26}_{-0.22}$ & $0.44^{+0.26}_{-0.21}$ & data \\
$\eta$ & U$(-0.95,\,4)$ & $-0.14^{+0.33}_{-0.26}$ & $-0.13^{+0.29}_{-0.27}$ & data \\
$g$ & U$(-2,\,2)$ & $-0.27^{+0.14}_{-0.08}$ & $-0.27^{+0.12}_{-0.08}$ & data \\
\hline
\multicolumn{5}{@{}l}{\emph{metallicity: maximum}} \\
$\alpha$ & U$(-4,\,8)$ & $1.8^{+3.1}_{-4.8}$ & $0.8^{+3.2}_{-4.0}$ & prior \\
$m_{\rm min}$ & U$(3,\,9)$ & $5.8^{+1.5}_{-1.8}$ & $6.1^{+1.4}_{-1.7}$ & data \\
$\delta_m$ & U$(0.01,\,10)$ & $4.1^{+5.0}_{-3.7}$ & $3.1^{+4.8}_{-2.8}$ & prior \\
$\eta_{\rm max}$ & log-U$(2,\,50)$ & $8^{+21}_{-5}$ & $7.7^{+8.7}_{-4.9}$ & sens., UL \\
$m_{\rm edge}$ & U$(15,\,150)$ & $86^{+56}_{-51}$ & $59^{+76}_{-31}$ & prior, sens. \\
$m_{\rm cap,\odot}$ & U$(5,\,100)$ & $8^{+72}_{-3}$ & $7^{+17}_{-2}$ & prior, sens., UL \\
$s_{\rm cap}$ & U$(-1,\,3)$ & $0.7^{+1.9}_{-0.4}$ & $0.7^{+2.1}_{-0.4}$ & data \\
$k_{\rm soft}$ & log-U$(0.1,\,10)$ & $0.9^{+6.7}_{-0.8}$ & $1^{+14}_{-1}$ & prior, sens., UL \\
$\beta$ & U$(-2,\,2)$ & $0.44^{+0.26}_{-0.23}$ & $0.45^{+0.25}_{-0.22}$ & data \\
$\eta$ & U$(-0.95,\,4)$ & $-0.15^{+0.29}_{-0.25}$ & $-0.15^{+0.31}_{-0.24}$ & data \\
\hline
\multicolumn{5}{@{}l}{\emph{metallicity: none}} \\
$\alpha$ & U$(-4,\,8)$ & $4.3^{+1.5}_{-1.2}$ & $4.3^{+1.6}_{-1.1}$ & data \\
$m_{\rm min}$ & U$(3,\,9)$ & $6.0^{+1.3}_{-1.8}$ & $6.1^{+1.3}_{-1.8}$ & data \\
$\delta_m$ & U$(0.01,\,10)$ & $2.9^{+4.9}_{-2.6}$ & $2.7^{+4.7}_{-2.4}$ & prior, UL \\
$\eta_{\rm max}$ & log-U$(2,\,50)$ & $10^{+32}_{-8}$ & $10^{+70}_{-8}$ & prior, sens., UL \\
$m_{\rm max}$ & U$(15,\,150)$ & $92^{+51}_{-54}$ & $91^{+53}_{-52}$ & prior \\
$\beta$ & U$(-2,\,2)$ & $0.44^{+0.26}_{-0.22}$ & $0.44^{+0.26}_{-0.21}$ & data \\
$\eta$ & U$(-0.95,\,4)$ & $-0.13^{+0.31}_{-0.26}$ & $-0.13^{+0.33}_{-0.25}$ & data \\
\hline
\end{tabular}
\end{minipage}}
\end{table*}

}{\par\noindent\textit{The table of priors
(tables/tab\_priors.tex) is missing: upload the folder for\_overleaf written by the analysis code.}\par}

\end{document}